\documentclass[fleqn,usenatbib]{mnras}

\usepackage{newtxtext,newtxmath}

\usepackage[T1]{fontenc}

\DeclareRobustCommand{\VAN}[3]{#2}
\let\VANthebibliography\thebibliography
\def\thebibliography{\DeclareRobustCommand{\VAN}[3]{##3}\VANthebibliography}

\usepackage{graphicx}	
\usepackage{amsmath}	
\usepackage{gensymb}
\usepackage{orcidlink}
\usepackage{color} 
\usepackage{hyperref}
\usepackage{cleveref}
\usepackage{verbatim}
\usepackage{xspace}
\usepackage[version=4]{mhchem}

\newcommand{\kms}{\mathrm{km\,s^{-1}}}
\newcommand{\Msun}{\mathrm{M_\odot}}

\newcommand{\Halpha}{H\ensuremath{\alpha}\xspace}
\newcommand{\forbidden}[2]{[#1\,\textsc{#2}]\xspace}
\newcommand{\OIII}{\forbidden{O}{iii}}

\newcommand{\Htwo}{\ensuremath{\mathrm{H}_2}\xspace}

\newcommand{\HII}{\ensuremath{\mathrm{H\,\textsc{ii}}}\xspace}

\crefname{section}{Section}{Sections}
\Crefname{section}{Section}{Sections}
\crefname{subsection}{Section}{Sections}
\Crefname{subsection}{Section}{Sections}
\crefname{subsubsection}{Section}{Sections}
\Crefname{subsubsection}{Section}{Sections}
\crefname{figure}{Fig.}{Figs.}      
\Crefname{figure}{Figure}{Figures}  
\crefname{equation}{equation}{equations}
\Crefname{equation}{Equation}{Equations}
\creflabelformat{equation}{#2#1#3}
\crefname{table}{Table}{Tables}
\Crefname{table}{Table}{Tables}
\crefname{enumi}{point}{points}
\Crefname{enumi}{Point}{Points}

\title[Multiphase outflows in VESTRAL]{Multiphase supernova--driven galactic outflows in the first billion years: insights from the star-by-star VESTRAL simulations}

\author[M. C. Smith et al.]{%
Matthew C. Smith\orcidlink{0000-0002-9849-877X}$^{1}$\thanks{E-mail: msmith@mpa-garching.mpg.de},
Dylan Nelson\orcidlink{0000-0001-8421-5890}$^{2,3}$,
Annalisa Pillepich\orcidlink{0000-0003-1065-9274}$^{4}$,
Eric Rohr\orcidlink{0000-0002-9183-5593}$^{1}$,
Bipradeep Saha\orcidlink{0000-0002-2329-7340}$^{4,5}$,
\newauthor
Ravishankar Anirudh\orcidlink{0000-0002-3071-3365}$^{4,5}$,
Shalini Kurinchi-Vendhan\orcidlink{0009-0007-8974-9016}$^{6}$,
Akanksha Kapahtia\orcidlink{0000-0003-0348-0065}$^{4}$,
Chris Byrohl\orcidlink{0000-0002-0885-8090}$^{7}$,
\newauthor
Kiara Jacob$^{2}$,
Aron Kordt\orcidlink{0009-0001-3638-9957}$^{2}$,
Simon C. O. Glover\orcidlink{0000-0001-6708-1317}$^{2}$
and Ralf S. Klessen\orcidlink{0000-0002-0560-3172}$^{2,3}$
\\
$^{1}$Max-Planck-Institut f{\"u}r Astrophysik, Karl-Schwarzschild-Str. 1, D-85748, Garching, Germany \\
$^{2}$Universit{\"a}t Heidelberg, Zentrum f{\"u}r Astronomie, Institut f{\"u}r Theoretische Astrophysik, Albert-Ueberle-Str. 2, D-69120 Heidelberg, Germany \\
$^{3}$Universit{\"a}t Heidelberg, Interdisziplin{\"a}res Zentrum f{\"u}r Wissenschaftliches Rechnen, INF 205, D-69120 Heidelberg, Germany \\
$^{4}$Max-Planck-Institut f{\"u}r Astronomie, K{\"o}nigstuhl 17, D-69117 Heidelberg, Germany \\
$^{5}$Fakult{\"a}t f{\"u}r Physik und Astronomie, Universit{\"a}t Heidelberg, Im Neuenheimer Feld 226, 69120 Heidelberg, Germany \\
$^{6}$McWilliams Center for Cosmology and Astrophysics, Carnegie Mellon University, Pittsburgh 15213, United States of America \\
$^{7}$Kavli Institute for Particle Astrophysics and Cosmology, Department of Physics, Stanford University, Stanford, CA 94305, USA
}

\date{Accepted YYYY Month DD; Received YYYY Month DD; in original form YYYY Month DD}

\pubyear{2026}

\begin{document}
\label{firstpage}
\pagerange{\pageref{firstpage}--\pageref{lastpage}}
\maketitle

\begin{abstract}
VESTRAL is a suite of high resolution cosmological zoom-in simulations,
targeting the stellar mass range $10^5 - 10^9\,\Msun$ at z = 5.5.
Achieving a baryonic mass resolution of $3\,\Msun$ and modelling star formation and stellar feedback
with a star-by-star approach, provided by the \textsc{Imladris} model,
VESTRAL is uniquely placed to study galactic outflows in the early universe.
We give an overview of supernova--driven outflows in VESTRAL, finding a rich variety of phenomena, ranging from rapid
``blow-out'' events to quasi-steady wind launching.
We frequently see bursty star formation histories, driven by sequences of enhanced inflow,
increased star formation rates and resulting outflow driving.
These events are often triggered by mergers.
VESTRAL outflows are highly multiphase, with mass and energy typically divided between 
a $\sim10^4\,\mathrm{K}$ component moving at up to several 100~$\kms$
and a hot, fast phase that can exceed $10^7\,\mathrm{K}$ and 1000~$\kms$.
Taken at face value, we find mass loading factors that are largely consistent with
JWST observations of low mass systems during the Epoch of Reionization.
VESTRAL mass loadings decline with increasing stellar mass, while energy loadings remain relatively constant.
The resulting increase in outflow specific energy with stellar mass manifests as a rising fraction of the total
mass outflow rate that is contained in the hot, fast phase:
the mass outflow fraction carried by gas with $T > 10^{4.5}\,\mathrm{K}$
increases as $\sim M_\star^{0.3}$, reaching $\sim$40 per cent at $M_\star \sim 10^8\,\Msun$.
In turn, this implies an evolving fraction of the total mass flux detectable
in rest-frame optical emission lines as a function of galaxy properties, with consequences for the
physical interpretation of observed outflow scaling relations.
\end{abstract}




\section{Introduction} \label{sec:intro}
Galactic outflows are an important component in the evolution of a galaxy,
driving material through the outward portion of the baryon cycle \citep{Tumlinson2017}.
By redistributing mass, energy and metals over a large range of scales,
they regulate galaxy stellar masses, the baryon content of haloes and set
the metallicity of stars, the interstellar, circumgalactic- and intergalactic media (ISM, CGM, IGM) \citep[e.g.][]{Somerville2015,Naab2017,Thompson2024}.
Galactic winds driven by stellar feedback (as opposed to active galactic nuclei, AGN)
are particularly important for galaxies below $L^\star$ \citep{Dekel1986}.
Understanding outflows is especially pressing in the early Universe.
By regulating the gas content of haloes which are, at this epoch,
far less massive than their present--day descendents yet much denser (with correspondingly shorter dynamical times),
outflows may play a significant role
in shaping both the overall efficiency and burstiness of star formation.
At $z > 6$, JWST has found evidence of bursty star formation and temporarily
quenched galaxies \citep[e.g.][]{Endsley2024,Looser2024,Dressler2024}.
Additionally, properties of outflows from galaxies at early times
regulate the enrichment history of the IGM \citep{Madau2001,Oppenheimer2006}.

Galactic winds are well studied in the local universe.
They are typically composed of highly multiphase material
\citep{Veilleux2005,Veilleux2020,Thompson2024}.
The balance of mass and energy is divided non-uniformly between the various
phases, so any one observational tracer provides an incomplete accounting
of the the total budget.
As an example, the prototypical starburst--driven wind
of M82 features a SN-heated hot phase
which reaches $\sim1400$--$2200\,\kms$,
while its \Halpha-emitting filaments, which likely form
a larger contribution to the total mass flux,
are far slower ($\sim600\,\kms$; \citealt{Strickland2009}).
Polycyclic aromatic hydrocarbon (PAH) emission reveals
another spatially distinct cold, dense and dusty phase
that traces molecular gas
\citep{Engelbracht2006,Bolatto2024,Fisher2025,Lopez2026}.
In more massive systems, such as local (U)LIRGS (including AGN hosts),
the mass flux can be dominated by neutral atomic and molecular phases,
with negligible contribution from ionised material \citep{Fluetsch2021}.
From a theoretical perspective,
cool ($\sim10^4$~K and below)
gas is expected to carry most of the wind mass,
while the hot gas carries the energy and metals \citep[e.g.][]{Li2017,Kim2020a}.

In recent years, ALMA and JWST have opened a new observational window into
the properties of outflows in the early universe.
ALMA observations of \forbidden{C}{ii} trace cool, predominantly neutral
outflows, thus far largely in massive or highly star-forming systems \citep{Maiolino2012,Cicone2015,Gallerani2018,Ginolfi2020,Herrera-Camus2021}.
JWST added the capability
to observe outflows in lower mass galaxies ($M_\star\lesssim10^9\,\Msun$) for the first time,
into the Epoch of Reionization,
via rest-frame optical spectroscopy
\citep[e.g. \Halpha and \OIII,][]{Carniani2024,Xu2025,Cooper2025,Saldana-Lopez2025};
this traces warm, ionised gas alone.
While this new observational era is at an early stage,
first findings
have already provided plenty of interesting constraints on the operation
of the baryon cycle at high redshift, as well as many open questions.
Outflows (at least those that are detectable) appear to be more common
in galaxies with elevated star formation rates (SFRs).
Mass loadings may decline sharply with stellar mass and are
possibly lower than required by some theoretical models \citep[see e.g.][]{Carniani2024}.
Outflow velocities have little or no dependence on either stellar mass
or redshift.
There is a lack of consensus on whether the detected outflows can escape from the galaxy
or are confined as fountain flows.

However, even at high redshift, the ionised phase traced by these emission lines
may only be a small
component of the total mass flux.
As an illustration, albeit in a more massive system undergoing a merger,
HZ4 ($z \approx 5.5$) may have a neutral outflow (the kinematics are ambiguous)
traced by \forbidden{C}{ii} with ALMA that exceeds the mass outflow rate 
of the ionized phase by more than an order of magnitude
\citep[$\eta \gtrsim 1.5$ versus $\approx 0.03$;][]{Herrera-Camus2021,Parlanti2025}.
It is also possible that, in dense starbursting systems with highly correlated SNe,
a significant component of the outflowing mass
may be heated to temperatures above those detectable in
\Halpha or \OIII.
This leads to a crucial open question regarding the interpretation
of these new JWST observations in the context of the regulation of galaxy evolution:
what fraction of the total mass and energy outflow rate is captured
by warm, ionised tracers and how does this vary with galaxy properties?

There have been multiple studies of simulated galaxy outflows at high redshifts.
Some are drawn from coarse resolution simulations
that rely on highly effective models for the ISM and stellar feedback,
either with prescribed (launch) wind properties (e.g. TNG50, \citealt{Pillepich2018,Nelson2019a})
or calibrated thermal feedback (e.g. EAGLE, \citealt{Mitchell2020}).
Other simulations attempt to include a multiphase ISM,
with more explicit SN feedback, with or without calibration,
at baryonic resolutions of $\sim10^2$--$10^5\,\Msun$.
Analyses of this type of simulation include
examinations of outflows in FIRE \citep{Muratov2015,Pandya2021,Bassini2023}, \citet{Kimm2015}, SPICE \citep{Bhagwat2024,Bhagwat2026}, Azahar \citep{Martin-Alvarez2026} and THESAN-zoom \citep{Kannan2025,McClymont2025}.
Predictions of outflow mass loadings vary substantially between
models (see \cref{sub:comparison_to_simulations})
and can be sensitive to the design of subgrid models adopted to combat
the lack of resolution 
(e.g. SN feedback variants in \citealt{Kimm2015} and \citealt{Bhagwat2026})
or included physical processes (e.g. cosmic rays in \citealt{Martin-Alvarez2026}).

However, idealised, non-cosmological simulations have demonstrated the
importance of resolution in capturing emergent SN--driven outflows correctly
\citep[e.g.][]{Kim2015,Martizzi2015,Smith2018,Hu2019,Steinwandel2020,Rey2024}.
The efficiency with which outflows are launched and the balance of the
various phases depend sensitively on the spatio-temporal clustering 
of SNe 
\citep[e.g.][]{Girichidis2016,Gatto2017,Gentry2017,Kim2017,Li2017,Fielding2018}.
This in turn is regulated by, amongst other things,
pre-SN feedback such as radiation and stellar winds
\citep[e.g.][]{Emerick2018,Smith2021a,Rathjen2021}.
Capturing these processes and their spatial correlation
in a self-consistent manner requires the association of
stellar feedback with individual stars
\citep{Applebaum2020,Smith2021b},
rather than producing artificially correlated SNe from massive star
particles \citep{Smith2026}.
Such star-by-star simulations are becoming increasingly
common in idealised, non-cosmological simulations
\citep[e.g.][]{Hu2017,Emerick2019,Lahen2020,Gutcke2021,Andersson2023,Deng2024}.
However, due to the computational expense associated with
the required high resolution,
cosmological star-by-star simulations have so far generally been limited to faint $z = 0$ dwarfs \citep{Gutcke2022,Andersson2025,Hirai2025,Jeon2026,Deng2026} or volumes stopping at very high redshift \citep[e.g. $z = 14.5$,][]{Brauer2025}.
In between these regimes, we note the SIEGE simulations, which target a halo with
$M_\mathrm{vir} \sim4\times10^9\,\Msun$ at $z = 6.14$ \citep{Calura2022,Pascale2023,Pascale2025}.

The VESTRAL suite, introduced in Nelson et al. 2026,
combines the required high resolution (reaching $3\,\Msun$ baryonic mass
for many of our systems), detailed ISM physics
and star-by-star star formation and feedback
\citep[provided by the \textsc{Imladris} model,][]{Smith2026} 
with a broad selection of galaxies in the full cosmological context.
We performed cosmological zoom-in simulations
of haloes selected from the TNG50 volume 
\citep{Nelson2019a,Pillepich2019} at
$z = 5.5$, with galaxies reaching stellar masses of $\sim10^9\,\Msun$.
The most massive of our simulated galaxies
thus overlap with the masses of the JWST rest-frame optical
outflow observations.
In addition to the full description and overview of the VESTRAL suite
found in Nelson et al. 2026,
additional first analyses of the simulations include
the prevalence and properties of galactic discs (Anirudh et al. in prep.),
the growth of black holes (Kurinchi-Vendhan et al. in prep.),
the thermodynamic and kinematic impact of SNe on their ambient gas (Saha et al. in prep.),
the large scale enrichment of the IGM from low mass galaxies (Kapahtia et al. in prep.),
the formation and properties of star clusters (Nelson et al. in prep.).
and the emergence of nuclear star clusters (Pillepich et al. in prep.).

In this work, we provide a first overview of the properties
of outflows from VESTRAL galaxies
and their regulation of the baryon content of haloes.
We aim to understand: (i) How do mass and energy loadings scale with stellar mass when SN feedback is resolved?
(ii) How is the outflow partitioned between its various phases, and what fraction 
of the total mass and energy budget would warm, ionised tracers see? 
(iii) To what extent do stellar feedback--driven outflows regulate the baryon content
of haloes at these masses, particularly in comparison to the UV background?
For this first overview, we deliberately use well-posed, simulation-space metrics
(e.g. mass fluxes through shells), comparing to observations at face value only.
To complete the picture, subsequent work will fully forward-model
our simulations to properly compare to the observations in the observational space
(i.e. emission line profiles).
This work is structured as follows:
we briefly introduce the relevant details of the VESTRAL suite
and its adopted physical model
(but see Nelson et al. 2026 for a full introduction,
as well as \citealt{Smith2026} for details of the \textsc{Imladris} model),
as well as the analysis methodology adopted in this work,
in \cref{sec:methods}.
\cref{sec:results} presents the results of our analysis,
while \cref{sec:discussion} discusses these results
in the context of both observations and existing simulations.
We summarise our findings in \cref{sec:conclusion}.

\section{Methods} \label{sec:methods}
\subsection{The simulation suite}
VESTRAL is a series of cosmological ``zoom-in'' simulations,
run until $z = 5.5$; the simulations therefore cover approximately
the first billion years of cosmic time, including the Epoch of Reionization.
Full details of the selection and construction of
the initial conditions can be found in the presentation paper, Nelson et al. 2026,
though we summarise the salient points here.
VESTRAL comprises twelve individual zoom-in simulations,
selected from the TNG50 simulation \citep{Nelson2019a,Pillepich2019}.
Each simulation is run at three resolution levels, labelled
L16, L15 and L14.
L16 has a target gas mass 
and dark matter mass resolution of $3\,\Msun$ and $16\,\Msun$,
respectively.
\textsc{Arepo}'s (de)refinement scheme keeps cells within a factor
of two of the target gas mass resolution.
There is also a spread in star particle mass, due to the star-by-star scheme,
as described in the next section. 
Star and dark matter particles have comoving softening lengths of
0.4~cpc and 18~cpc, respectively. At $z = 6$, these
correspond to proper softening lengths of 0.06~pc and 2.6~pc, respectively.
Gas cells have adaptive gravitational softening lengths equal to
2.5 times the cell radius, with a minimum of 0.3~cpc (0.04~pc at $z = 6$).
L15 and L14 have coarser mass resolutions by a factor 8 and 64, respectively,
with correspondingly coarser spatial resolution (factors of 2 and 8).

\begin{table}
\centering
\caption{Halo masses, stellar masses and halo radii (in physical units) at $z = 5.5$ for the target haloes analysed in this work. The halo label inherits the subhalo ID in the TNG50 simulation, from which the zoom-in region was drawn, and the resolution level. L14, L15 and L16 correspond to gas mass resolutions of $192\,\Msun$, $24\,\Msun$ and $3\,\Msun$, respectively.
Each target halo comes from a unique zoom-in simulation, with the exception of h31619aL15 and h31619bL15, which are two distinct haloes in the same simulation.
As described in the text, the high resolution regions of the simulations also contain many additional uncontaminated haloes which were not the main target of the simulation,
not listed in this table, but included in some figures of this work.}
\label{tab:haloes}
\setlength{\tabcolsep}{5pt}
\begin{tabular}{lccc}
\hline\hline
Target halo & $\mathrm{log}_{10} \left(M_{200\mathrm{c}}\,\left[\Msun\right]\right)$ & $\mathrm{log}_{10} \left(M_\star\,\left[\Msun\right]\right)$ & $r_{200\mathrm{c}}\,\left[\mathrm{kpc}\right]$\\
\hline
h1958L14    & 10.1 & 8.7 & 11.1 \\
h5072L14    & 10.0 & 8.5 & 10.6 \\
h15581L15   & 9.6  & 7.5 & 7.5 \\
h23908L15   & 9.5  & 7.7 & 7.2 \\
h31619aL15  & 9.1  & 7.1 & 4.9 \\
h31619bL15  & 9.0  & 7.3 & 4.8 \\
h73172L15   & 9.1  & 7.7 & 5.1 \\
h219612L16  & 8.7  & 6.7 & 3.8 \\
h311384L16  & 8.5  & 6.4 & 3.4 \\
h446076L16  & 8.2  & 5.4 & 2.5 \\
h539722L16  & 8.4  & 5.6 & 3.0 \\
h844537L16  & 8.0  & 4.9 & 2.3 \\
\hline
\end{tabular}
\end{table}

For this paper, we analyse all simulations that have reached $z = 5.5$
at the highest resolution available at the time of writing.
This yields 11 individual simulations: five at L16, four at L15 and two at L14.
We refer to each simulation by the designated subhalo ID from the parent TNG50 simulation
from which they were drawn and the resolution level, for example h219612L16.
We focus our analysis on the main haloes of each zoom-in (i.e. the halo identified in the parent zoom-in), which we refer to as "target haloes"
in this work. Upon running at high resolution, simulation h31619L15 yielded two distinct target haloes,
which we label h31619aL15 and h31619bL15. This paper therefore analyses 12 target haloes,
the halo and stellar masses of which are given in \cref{tab:haloes}.
Additionally, the zoom-in regions contain many additional uncontaminated (no low resolution particles within $r_{200\mathrm{c}}$ or the FoF group) haloes.
We include them in some population level analysis, but caution that they are not an unbiased
sample as by definition they are close neighbours to our target haloes (many of which merge with the target during the course of the simulation).

\subsection{Numerical model} \label{subsec:model}
The VESTRAL simulations make use of the \textsc{Arepo} code \citep{Springel2010,Pakmor2016,Weinberger2020} to solve gravity and hydrodynamics.
The former is treated with a hybrid TreePM scheme, while the latter uses a finite volume scheme with an unstructured, moving mesh based on a Voronoi tessellation.

VESTRAL includes the multiphase ISM, star formation and stellar feedback using the \textsc{Imladris} model \citep{Smith2026}.
We refer the interested reader to that work for details, but summarise the included physics here.
Gas with a thermal Jeans mass smaller than 8 times the cell mass is eligible for star formation
and assigned a star formation rate (SFR) such that gas is consumed on a free-fall timescale (i.e. a Schmidt law with unity efficiency). Additionally, when the thermal Jeans mass is smaller than half a cell mass or when the gas density exceeds $10^6\,\mathrm{cm^{-3}}$, star formation is instantly triggered.\footnote{This is a slight modification of the prescription used in the simulations presented in \citet{Smith2026} which included instant star formation at a density threshold of $10^5\,\mathrm{cm^{-3}}$.}
\textsc{Imladris} samples individual stars from an initial mass function (IMF), rather than using an IMF--averaged approach. VESTRAL uses a \citet{Kroupa2001} IMF with a mass range of $0.08 - 150\,\Msun$.
At the highest resolutions (L15 and L16), \textsc{Imladris} operates in star-by-star mode, with
individual star particles representing individual stars.
At our L16 (L15) resolution levels, described below, all stars of $3\Msun$ ($5\Msun$)
or higher are treated with individual particles, with lower mass stars (which do not contribute significantly to stellar feedback) treated with an IMF--averaged prescription.
At our L14 resolution level, we use \textsc{Imladris}'s discretised population mode,
grouping individually tracked stars together into star particles, equal to the mass of the gas cell from which they were born.

In both cases, all stellar feedback outputs are linked to the evolution of the individually tracked stars.
The adopted evolutionary tracks are as described in \citet{Smith2026},
predominantly based on the PARSEC v2.0 release \citep{Costa2025}.
Supernovae, including core-collapse supernovae (CCSNe), pulsational pair instability (PPISNe) and pair-instability (PISNe), are triggered at the end-of-life
for stars flagged as progenitors in the evolutionary tracks.
For the metallicities encountered here, the CCSNe progenitors are in the mass range $8-24\,\Msun$,
with the PPISNe and PISNe occurring at much higher masses with a stronger metallicity dependence (see \citealt{Costa2025} for details). We also include Type Ia SNe stochastically using a prescribed delay-time distribution \citep{Maoz2017}.
The construction of ejecta mass and yield tables are described in detail in \citet{Smith2026}.
We make the simplifying assumption that all SNe explode with a fixed energy of $10^{51}\,\mathrm{ergs}$, in
order to avoid uncertainties in the more exotic supernova channels, particularly PPISNe and PISNe,
having too large an impact on the simulations.
For reference, under this assumption, combined with the PARSEC determination of end-of-life fate,
integrated across our IMF, PPISNe and PISNe produce $\sim0.03-0.06$ as much
energy as CCSNe for the metallicities encountered in VESTRAL.
If we were to instead assign individual explosion energies to the PPISNe and PISNe according to literature values \citep{Heger2002,Woosley2017}, this share would shift to $\sim0.01-0.2$.

When the Sedov-Taylor (ST) phase of a SN is predicted to be highly resolved, the SN energy is injected as a thermal dump into the gas cell hosting the star, along with associated mass, metals and the corresponding portion of the momentum of the progenitor star.
Otherwise, \textsc{Imladris} falls back to a mechanical feedback scheme, injecting energy and momentum to the host cell and its natural neighbours in a manner that compensates for missing the energy-conserving ST phase.
We take a very strict criterion to determine which mode to use, requiring the host cell
diameter to be one tenth of the radius of the shell forming radius at the end of the ST phase.
\citet{Smith2018} showed that when the ST phase is resolved, thermal dump and mechanical feedback converge,
so being overcautious has no penalty.
Many works in the literature \citep[following][]{Kim2015} judge the ST phase to be well resolved if the shell-forming radius is spanned by 3 or more resolution elements.
Evaluating this metric using the properties of the host cell alone (i.e. assuming a homogeneous ambient medium at this density), L16 simulations resolve on average the ST phase of 94 per cent of their SNe, L15 resolve 55 percent and L14 resolve 10 per cent.

\textsc{Imladris} also includes other forms of stellar feedback in addition (and prior) to SNe.
Stellar winds from massive and AGB stars are included as a single injection event of mass, metals and momentum at the end of the star's life. Ionizing radiation is included using an overlapping anisotropic Str{\"o}mgren approximation \citep[see][]{Smith2021a}, balancing the ionizing photon budget against recombination in angular bins about the star in order to determine the size and geometry of its associated \HII region; this region is then fully ionized and a temperature floor of $10^4\,\mathrm{K}$ is imposed. Note that there is no photoionization of gas more than 50~pc away from a source, except by the UV background (described below). Far-UV radiation is tracked in two bands (6 - 11.2 eV and 11.2 - 13.6 eV). Dust attenuation and (in the case of Lyman-Werner radiation) self-shielding are evaluated locally to the gas element receiving the radiation, reducing the transport to a simple inverse square law distance dilution of the flux, evaluated with a combination of direct summation and a tree-based scheme.\footnote{Note that this radiation is not subject to the 50~pc limit imposed on the ionizing radiation.}

Cooling and chemistry is provided by the \textsc{Grackle} library \citep{Smith2017}.
This includes a non-equilibrium treatment of primordial species (including \Htwo),
along with tabulated equilibrium metal cooling rates. The two far-UV bands from local sources
provided by \textsc{Imladris} are passed to \textsc{Grackle} to provide photoelectric heating
on dust grains, photodissociation and UV-pumping of \Htwo \citep[the latter added to \textsc{Grackle} in][]{Smith2026}. We also include a time-varying, spatially uniform UV background, specifically
that of \citet{Faucher-Giguere2020}.
The contributions of the UV background to photoionization, photoheating, photodissociation
and photoelectric heating, as well as the modulation of the metal cooling rates,
were calculated for the VESTRAL suite, as described in Nelson et al. in prep., including a correction for self-shielding.
The code advects the 8 primordial chemical species required by the \textsc{Grackle} chemical network
(\ce{H}, \ce{H+}, \ce{H-}, \ce{H2}, \ce{H2+}, \ce{He}, \ce{He+}, and \ce{He++}).
We also track a total of 25 metal elements (C, N, O, F, Ne, Na, Mg, Al, Si, P, S,
Cl, Ar, K, Ca, Sc, Ti, V, Cr, Mn, Fe, Co, Ni, Cu, Zn) plus a $Z_\mathrm{other}$ tracer that accounts for all additional untracked metals. Enrichment proceeds from stellar winds and SNe as described above.

Beyond the \textsc{Imladris} model, VESTRAL also includes prescriptions for supermassive black hole (SMBH) seeding, accretion, merging and AGN feedback, as described in Nelson et al. in prep.
As shown in that work (see also Kurinchi-Vendhan et al. in prep. for a detailed analysis),
the SMBHs in VESTRAL do not accrete efficiently. Accordingly, their feedback is minimal:
across all the simulations in the suite, the ratio of energy released as AGN feedback compared to SN feedback over the course of a simulation has a median
value $2.8\times10^{-4}$ and a maximum of $2.2\times10^{-3}$.
AGN feedback is therefore irrelevant in VESTRAL as far as outflow driving is concerned,
so we make no further mention of it in this work.

\subsection{Definitions} \label{subsec:definitions}
We now lay out various conventions and definitions of quantities used throughout this work.
Due to the complexities of galaxy formation, particularly at the redshifts and masses we treat here,
clean definitions of a "galaxy" or "halo", for example, are essentially impossible.
We therefore adopt conventions that we find most suited to our present analysis;
these may differ from similar works or indeed other analyses of the VESTRAL suite.

Our simulations are processed with \textsc{SubFind} (sub-)structure finder \citep{Springel2001,Dolag2009},
producing catalogs of friends-of-friends (FoF) groups (linking on the high resolution dark matter particles)
and ``subhaloes''.
Merger trees are constructed using \textsc{SubLink} \citep{Rodriguez-Gomez2015}; in this work we use the standard
approach of tracking progenitors by associating dark matter particles, rather than baryonic resolution elements (though other VESTRAL analysis papers may make use of the "galaxy" merger trees, which track baryons).
Due to the high resolution of the VESTRAL suite the typical interpretation of a \textsc{SubFind} subhalo as
a distinct galaxy (whether central or satellite) is less clear cut, as the algorithm frequently segments
bound stellar mass-dominated objects into their own subhalo. Additionally, from snapshot to snapshot,
member stars can ``flip'' backwards and forwards between the main galaxy subhalo and the separate objects,
muddling analysis. Therefore, in this work we do not use any properties of the subhalo catalog (e.g. masses)
with the exception of positions and velocities, instead measuring such properties directly from the full
particle set of the simulation. We take the location of the most bound subhalo member particle as the subhalo position and the mass-weighted velocity of all member particles as its bulk velocity;
these provide the reference frame for all analyses.
Many other definitions are possible (e.g. centre of total or stellar mass, density peaks etc.) but we have not found any significant or systematic impact on the results presented here.
We are generally concerned with analysis at the FoF group level in this work.
For time series analyses, we take the central subhalo of our FoF group of interest in the lowest redshift snapshot of the time window of interest and follow the main progenitor branch (the branch with the most massive history)
back in time. The progenitor subhalo is therefore not necessarily the ``central'' subhalo of its host FoF group all along the branch, though this is typical.

When $r_{200\mathrm{c}}$ and $M_{200\mathrm{c}}$ are quoted, these are relative to the critical density and are taken as the value assigned to the FoF group hosting a given subhalo. $v_{200\mathrm{c}}$ is then derived from these two values. The radial velocity of a resolution element, $v_r$, is defined relative to the relevant galaxy and we take the convention that positive values point away from the galaxy. When an escape velocity, $v_\mathrm{esc}$, is used, it refers to the escape velocity from the present galactocentric distance to $5r_{200\mathrm{c}}$; this is always computed under the approximation of spherical symmetry. 
It is frequently helpful to compare $v_\mathrm{esc}$ to the gas Bernoulli velocity, which for a given gas resolution element, we define by combining the radial velocity with the specific enthalpy:
\begin{equation}
v_\mathcal{B} = \sqrt{v_r^2 + \frac{2 c_\mathrm{s}^2}{\gamma - 1}},
\end{equation}
where $c_\mathrm{s} = \sqrt{\gamma P / \rho}$ is the sound speed and $\gamma = 5/3$.
This allows the thermal energy content to be included when estimating whether gas is likely to escape, rather than just the kinetic content alone; this is particularly important for energy--driven outflows.
The mass outflow rate through a given radius $r$ is calculated as
\begin{equation}
\dot{M}_\mathrm{out} = \sum_{v_r > 0}{\frac{m_\mathrm{cell} v_r}{\Delta r}},
\end{equation}
where the sum runs over all gas cells within a shell of thickness $\Delta r = 0.1 r$, centred on $r$, with positive $v_r$, and $m_\mathrm{cell}$ is the mass of a given cell.
Mass inflow rates, $\dot{M}_\mathrm{in}$, are calculated in an analogous manner, for cells with $v_r < 0$, though we take the sign convention that $\dot{M}_\mathrm{in}$ is always positive. We also measure the mass outflow rate for gas with radial velocities above $v_{200\mathrm{c}}$, $\dot{M}^{>v_{200\mathrm{c}}}_\mathrm{out}$.
This is an approximate measure of gas outflows that are dynamically relevant compared to the velocity scale of the halo, compared to general churning motions (particularly prevalent at small $r$), while not requiring gas to be completely unbound.
Our final mass outflow definition is $\dot{M}^{v_{\mathcal{B},\mathrm{esc}}}_\mathrm{out}$, which only considers gas with $v_\mathcal{B} > v_\mathrm{esc}$.
We define energy outflow rates, accounting for both kinetic energy and enthalpy flux, as:
\begin{equation}
\dot{E}_\mathrm{out} = \sum_{v_r > 0}{\frac{m_\mathrm{cell} v_r}{{\Delta r}} \left(\frac{1}{2}v^2 + \frac{1}{\gamma - 1} c_\mathrm{s}^2  \right)}.
\end{equation}
The quantities $\dot{E}_\mathrm{in}$, $\dot{E}^{>v_{200\mathrm{c}}}_\mathrm{out}$ and $\dot{E}^{v_{\mathcal{B},\mathrm{esc}}}_\mathrm{out}$ are
defined in an analogous manner to their mass flow equivalents.

Star formation rates (SFR), $\dot{M}_\star$, are determined from the mass of stars younger than 10~Myr within a sphere.
Note that no distinction is made according to whether the stars are bound to the central galaxy or their origin (e.g. in-situ vs ex-situ);
it is purely a spatial selection.
In this work we are generally comparing SFRs and outflows,
so the size of the enclosing sphere is always the same as the radius of the shell through which the outflow is being measured (typically $0.2r_{200\mathrm{c}}$ or $r_{200\mathrm{c}}$).
Instantaneous mass and energy loading factors are defined as
\begin{equation}
\eta_M = \frac{\dot{M}_\mathrm{out}}{\dot{M}_\star}
\end{equation}
and
\begin{equation}
\eta_E = \frac{\dot{E}_\mathrm{out}}{u_\star \dot{M}_\star},
\end{equation}
where $u_\star$ is a reference specific energy associated with stellar feedback.
We take $u_\star = 8.7\times10^{48}\,\mathrm{erg\,\Msun^{-1}}$,
corresponding to one supernova for every $115\,\Msun$ of stars formed.
This value is obtained from our adopted IMF and the mass range of CCSNe
as given in our stellar evolutionary tables for typical metallicities encountered in our galaxies.
It omits the feedback energy of our PPISN/PISN and Type Ia SNe (which contribute negligible amounts of energy
compared to the CCSNe, see \cref{subsec:model}), as well as energy injection from stellar winds or radiation (photoionizing, photodissociating
and photoelectric heating) as they are unlikely to contribute significantly to galactic outflow driving.
We define $\eta^{>v_{200\mathrm{c}}}_{M}$, $\eta^{>v_{200\mathrm{c}}}_{E}$, $\eta^{v_{\mathcal{B},\mathrm{esc}}}_{M}$ and $\eta^{v_{\mathcal{B},\mathrm{esc}}}_{E}$
in an analogous manner.
We also report time--averaged loading factors throughout this work. This is defined as the ratio between the average mass (or energy) outflow rate over the time window
and the average SFR over the window (as opposed to the average of the instantaneous loading).
Note that the average SFR used here is the average of the 10~Myr derived SFRs over the time window, rather than derived from the mass of stars born during the window
(this distinction matters because of the occurrence of galaxy mergers which can bring in older stellar populations whose SNe exploded well outside the measurement sphere).

\section{Results} \label{sec:results}
\subsection{Illustrative examples of VESTRAL outflows} \label{subsec:illustration}

\begin{figure*}
\centering
\includegraphics{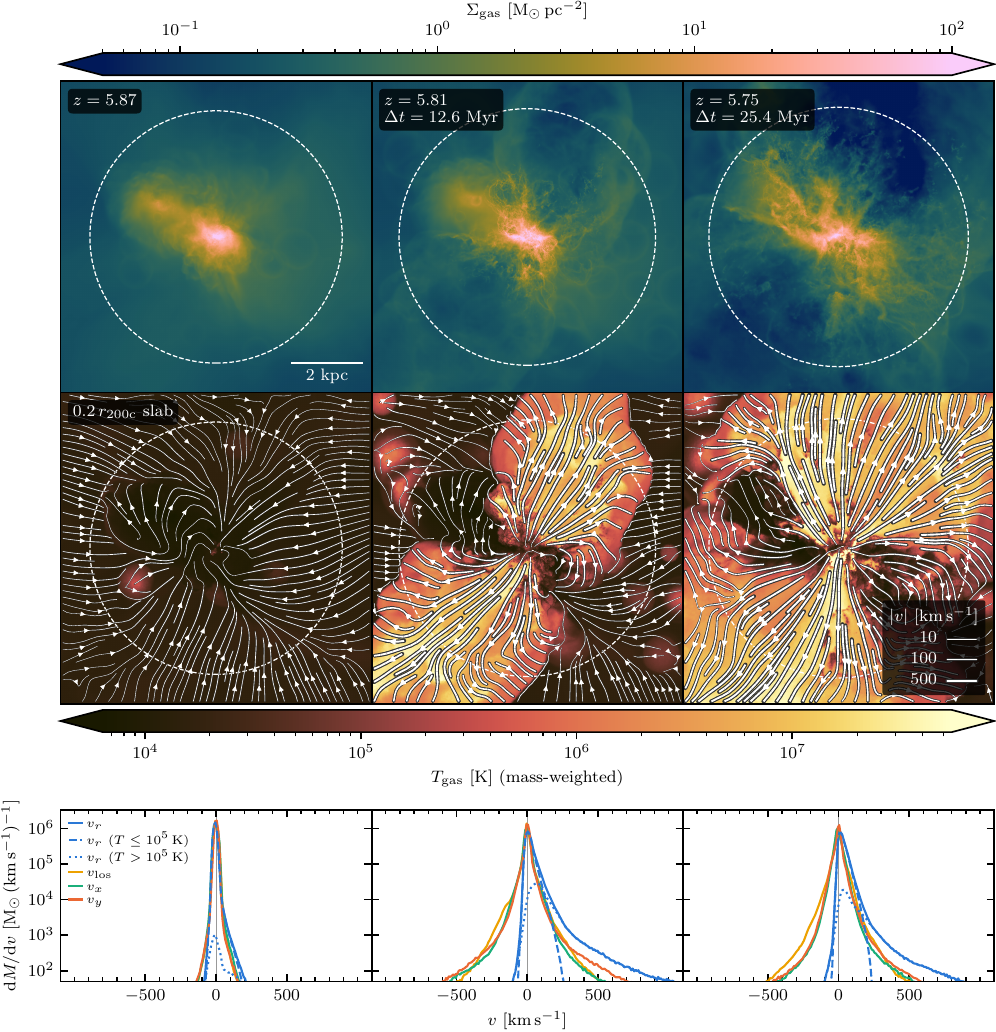}
\caption{A ``blow-out'' event in the target halo of h219612L16 over a $\sim$25~Myr period, beginning at $z = 5.87$. The top row shows gas column density at three instances.
The framing is constant for all maps, with a side-length of $2.4r_{200\mathrm{c}}$ (using the final value of $r_{200\mathrm{c}}$). The projection also occurs along a depth of $2.4r_{200\mathrm{c}}$
i.e. we project through a cube.
$r_{200\mathrm{c}}$ is indicated with a dashed circle. The orientation of the projection has been chosen to highlight the outflow.
Below, we show a map of mass-weighted temperature, projected through a thinner slab of thickness $0.2r_{200\mathrm{c}}$.
Superimposed are streamlines indicating the mass-weighted gas velocity in the plane of the slab.
The bottom row shows mass-weighted distributions of velocity, in various components. We show the distribution of
radial velocity, $v_r$, within the $r_{200\mathrm{c}}$ sphere. This is also broken down into components cooler or hotter than $10^5\,\mathrm{K}$.
We also show distributions of velocities along the line-of-sight, x and y directions. These are measured in cylinders of radius $r_{200\mathrm{c}}$
and the same depth as the image ($2.4r_{200\mathrm{c}}$).
Following a starburst, correlated SNe drive an outflow.
The first panel catches the early stages, as the ISM begins to be pushed outwards.
In the centre panel, the SN superbubble has vented out of the ISM, driving a bipolar, hot, fast and low density outflow into the halo.
By the last panel, the hot outflow has expanded, while a pressure wave has swept through the rest of the halo,
leading to the evacuation of gas of all phases in all directions.
} 
\label{fig:image_219612_L16}
\end{figure*}

As we shall show, our suite of simulations exhibits a wide diversity of outflow phenomena.
Before embarking on a quantitative analysis, we begin by showing three illustrative examples
of outflow behaviour.
The first is that of starburst--driven ``blow-out'', an example of which is given in \cref{fig:image_219612_L16}.
This shows the target halo of h219612L16 beginning at $z = 5.87$ over a 25~Myr period.
The galaxy has just undergone a substantial starburst (one of the most extreme in our sample):
it has a stellar mass of $6.3 \times 10^6\,\Msun$
of which $\sim1/3$ was formed in the preceding 10~Myr.
The resulting burst of highly correlated SNe has just begun.
We show total gas column density maps, integrated through a cube of $2.4r_{200\mathrm{c}}$
and mass-weighted temperature maps integrated through a thinner slab of thickness $0.2r_{200\mathrm{c}}$.
The latter has the velocity field superimposed with streamlines.
All projections used in this work were generated with the Voronoi tessellation ray-tracing code
\textsc{vortrace}\footnote{\url{https://vortrace.readthedocs.io}}
(Beane \& Smith in prep.).
We also show the mass-weighted distribution of velocities along various orientations:
$v_r$ within a sphere of $r_{200\mathrm{c}}$ (also broken down into components cooler or hotter than $10^5\,\mathrm{K}$),
and velocity projected inside a cylinder of radius $r_{200\mathrm{c}}$ with the same depth as the image ($2.4r_{200\mathrm{c}}$)
aligned in each of the Cartesian directions relative to the image frame.

In the first panel, at $z = 5.87$, gas is centrally concentrated in the galaxy having been driven
there by a merger (which triggered the starburst).
An over-density of gas extending into the halo, aligned north-west in the image, is leftover from this event.
The velocity field in the halo predominantly points inwards, with a slight rotational motion associated
with the gas tail leftover from the merger.
The mass-weighted velocity distribution is dominated by central ISM gas and is therefore for the most part
symmetric about $0\,\kms$. However, there is a slight ``blue-wards'' tail as the first SNe of the burst
are beginning to start unbinding the ISM. This component is dominated by gas $<10^{5}\,\mathrm{K}$;
the SNe have not yet broken out of the dense gas, so this outflowing material is predominantly
ISM mixed with or pushed outwards by expanding SN bubbles.

The situation has changed substantially by the second panel, 12.6~Myr later.
The ISM has been significantly disrupted, with the SFR having been essentially
terminated (a drop by 2 orders of magnitude compared to the previous panel).
The SN bubble has broken out of the ISM, causing a bipolar outflow of hot, fast
gas which already spans the halo, with minimal ISM material mixed in.
The velocity distributions have broadened substantially,
with material moving up to $\sim1000\,\kms$.
The component of the velocity distribution making up the highest velocities
is entirely composed of gas hotter than $10^5\,\mathrm{K}$, but the colder gas
velocity distribution has also gained substantial positive radial velocities
as gas is blown outwards.
Where the hot wind meets CGM/IGM material, it deflects it.
However, at this point, halo gas off the axis of the bipolar wind
is essentially undisturbed, with the velocity field in these areas
largely unchanged from the previous panel.
In the last panel, another 12.8~Myr later, the situation has changed again.
The entire halo has been pressurised, so gas of all phases is now swept up and
flowing outwards, including material outside the hot wind.
Outflows are completely dominant over inflows on the halo scale by several orders
of magnitude for the rest of the simulation (to $z = 5.5$).

\begin{figure*}
\centering
\includegraphics{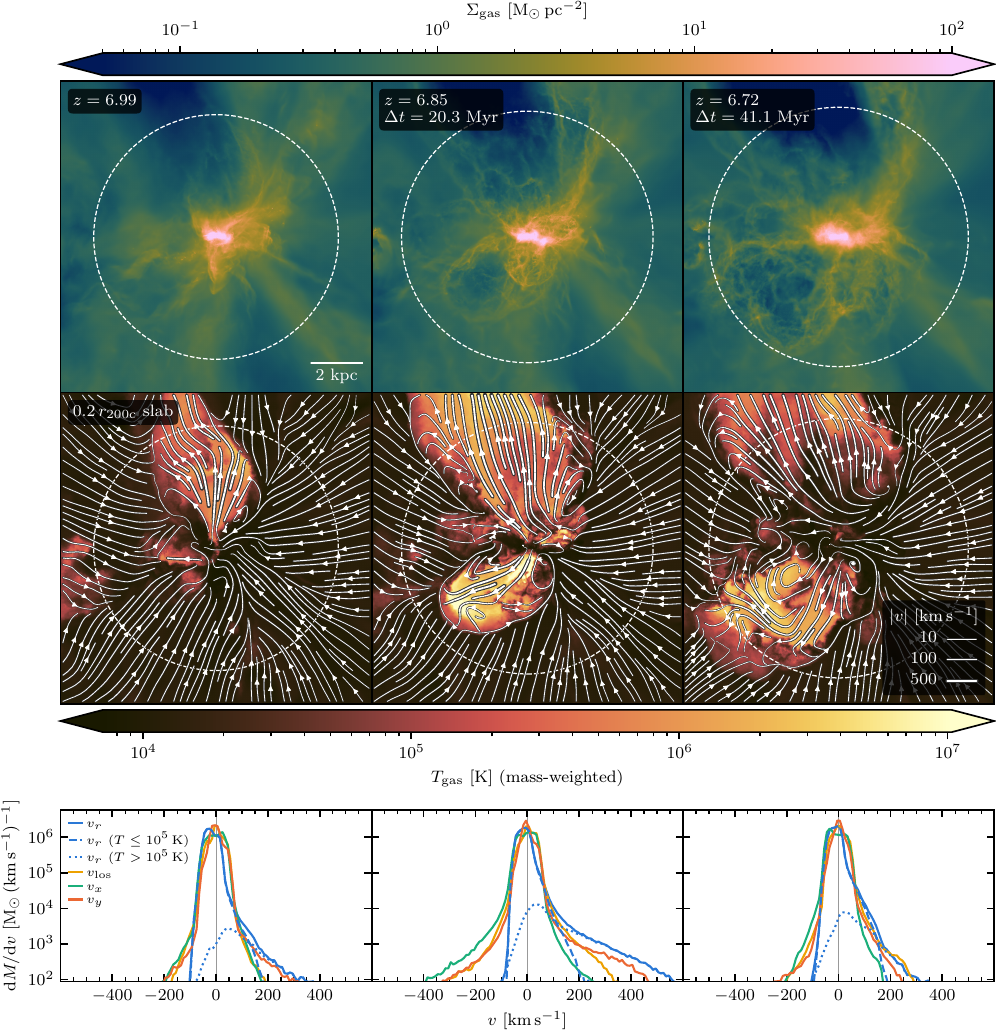}
\caption{This figure has the same configuration as \cref{fig:image_219612_L16}, this time for the main
halo of h23908L15 over a $\sim$40~Myr period beginning at $z = 6.99$.
The orientation of the projection has been chosen to highlight the outflows.
The galaxy experiences several bursts of SN feedback. These vent out of the ISM without completely disrupting it
and do not substantially impede inflows. Some of the outflow material can be seen to be cycling back before it escapes the halo.
The outflows are substantially asymmetric.
} 
\label{fig:image_23908_L15} 
\end{figure*}

In \cref{fig:image_23908_L15} we show another scenario, that of subdominant outflows during a period of relatively steady star formation.
We show the same quantities as \cref{fig:image_219612_L16}, this time for the target halo of h23908L15 over a 40~Myr period beginning at $z = 6.99$.
The galaxy has a stellar mass of $3.7\times10^7\,\Msun$ at this point and maintains a SFR that oscillates slightly between $0.05 - 0.13\,\Msun\,\mathrm{yr^{-1}}$
over the period shown.
This star formation leads to pockets of SN feedback, which vent from the ISM from time to time.
In the three panels shown, an outflow has just broken outwards in the north direction (in the image frame).
20~Myr later, a separate hot lobe has broken out on the other side of the galaxy, though not directly opposite
(i.e. this is not a classical bipolar outflow).
The outflows do not occupy a large fraction of the halo volume (compared to the blow-out case we showed above).
Inflows are able to persist around them and penetrate to the ISM, dominating over the outflow rates.
Additionally, not all of the wind material is able to escape the halo, with much of it turning back.
The velocity field therefore varies substantially across the halo, with the
mass--weighted velocity distributions being significantly viewing angle dependent.

\begin{figure*}
\centering
\includegraphics{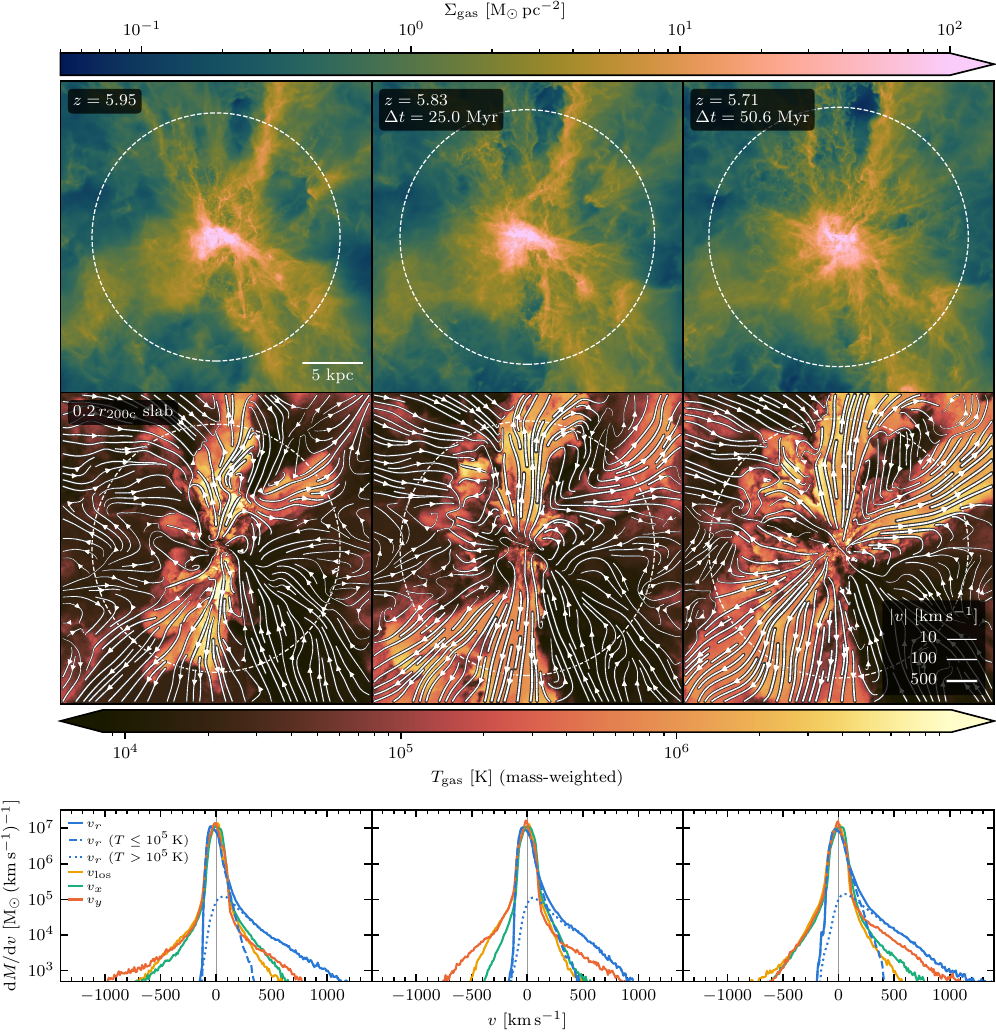}
\caption{This figure has the same configuration as \cref{fig:image_23908_L15,fig:image_23908_L15}, this time for the main
halo of h1958L14 (the most massive in this work) over a $\sim$50~Myr period beginning at $z = 5.95$.
The orientation of the projection has been chosen to highlight the simultaneous presence of outflows and inflows.
The galaxy launches consistent and strong outflows that are able to exit the halo.
However, the galaxy is also experiencing strong inflows along filaments, which the outflows do not disrupt.
This leads to a complex velocity field within the halo.
} 
\label{fig:image_1958_L14} 
\end{figure*}

\Cref{fig:image_1958_L14} illustrates another scenario, using our most massive system, h1958L14.
The halo is shown over a $\sim50$~Myr period, beginning at $z=5.95$.
Throughout this period, the galaxy has a stellar mass around $4\times10^8\,\Msun$
and is forming stars at $2-3\,\Msun\,\mathrm{yr^{-1}}$.
This high SFR sustains significant outflows, which exit the halo.
However, the galaxy is being fed by several dense gas filaments, which the outflows
are unable to disrupt. Thus, despite having slightly super-unity mass loading factors
(we shall show this quantitatively below), the net mass flux is down into the galaxy,
with the filaments delivering approximately twice the mass that is being expelled.
The distribution of gas within the halo is extremely complicated, while
the velocity field is correspondingly complex, with gas reaching
$1000\,\kms$ at temperatures of many millions of K flowing past cooler, dense filaments.

\subsection{Time evolution of SFRs, mass and energy outflow rates} \label{subsec:time_evolution}

\begin{figure*}
\centering
\includegraphics{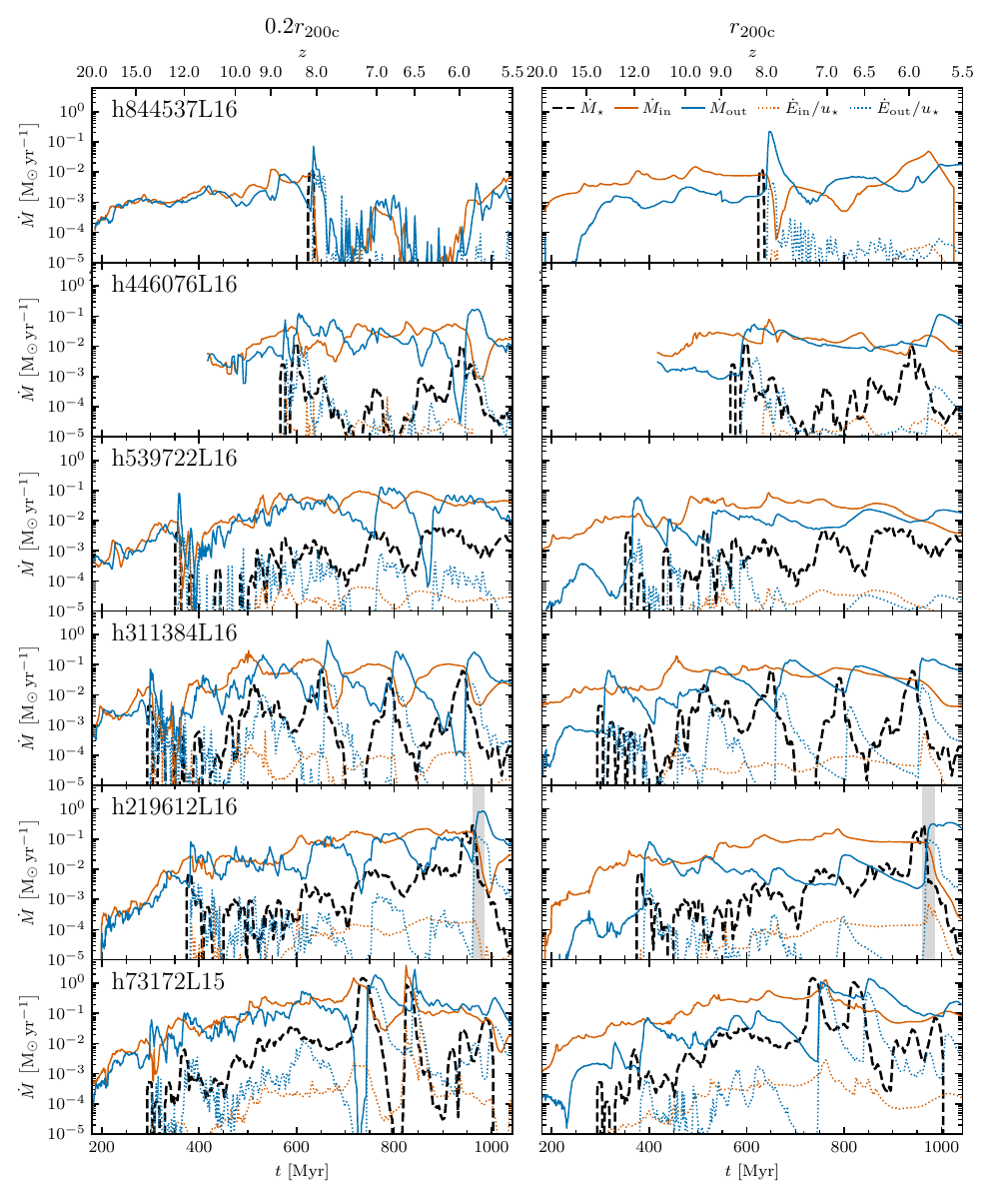}
\caption{Various mass and energy fluxes as a function of time for the target haloes of half of our zoom-in simulations (the remainder are presented
in \cref{fig:subs_flows_2}), following the main progenitor branch. Simulations run in order of increasing $z = 5.5$ halo mass from
top to bottom. The left column shows measurements within/through the inner halo region at $0.2r_{200\mathrm{c}}$. The right column shows
the same at $r_{200\mathrm{c}}$. We plot the SFR with a dashed line. Solid lines indicate the mass inflow and outflow rates.
Dotted lines indicate the energy inflow and outflow rates, normalised by $u_\star$; for the outflow, this effectively corresponds to the
SFR necessary to drive a flow with an energy loading of unity.
The shaded regions in the h219612L16 panels correspond to the time period illustrated in \cref{fig:image_219612_L16}.
A wide diversity of behaviours is evident, from starburst--driven blow-out and temporary quenching, to more quiescent periods.
In many cases (particularly in the inner halo), a rise and fall of inflow, SFR and outflow with a lag can be seen.
} 
\label{fig:subs_flows_1} 
\end{figure*}

\begin{figure*}
\centering
\includegraphics{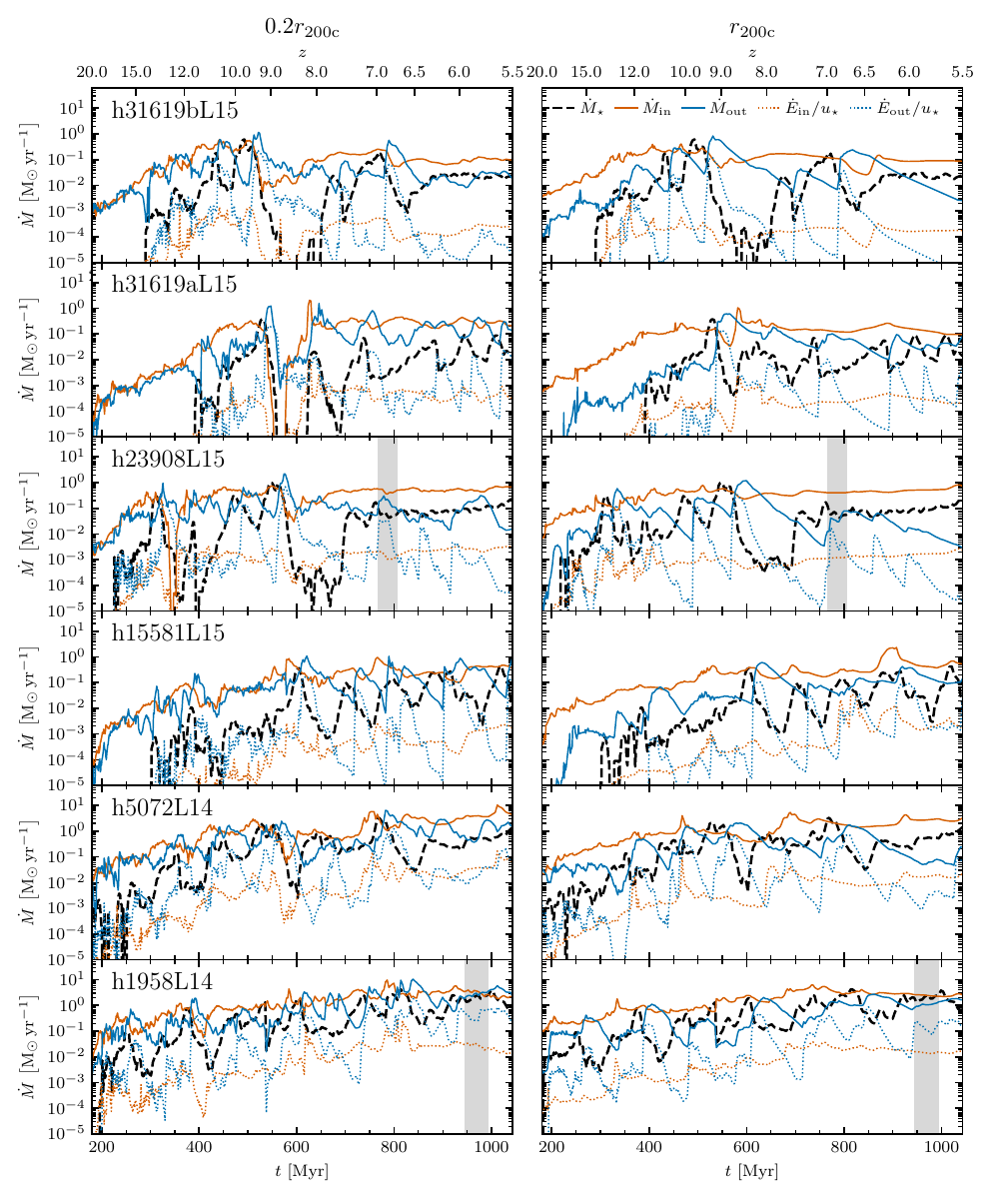}
\caption{A continuation of \cref{fig:subs_flows_1}, showing SFRs, mass and energy inflow/outflow rates as a function of time
for the remaining target haloes of our suite. Simulations are presented in increasing order of $z = 5.5$ halo mass from top to bottom.
The shaded regions in the h23908L15 and h1958L14 panels correspond to the time periods illustrated in \cref{fig:image_23908_L15,fig:image_1958_L14},
respectively.
The behaviour is qualitatively similar to that shown in \cref{fig:subs_flows_1}, with a wide variety of scenarios. However, in this higher
mass selection, complete quenching of star formation is rarer, with more sustained periods of simultaneous accretion and outflow
more common.
} 
\label{fig:subs_flows_2} 
\end{figure*}

\begin{figure*}
\centering
\includegraphics{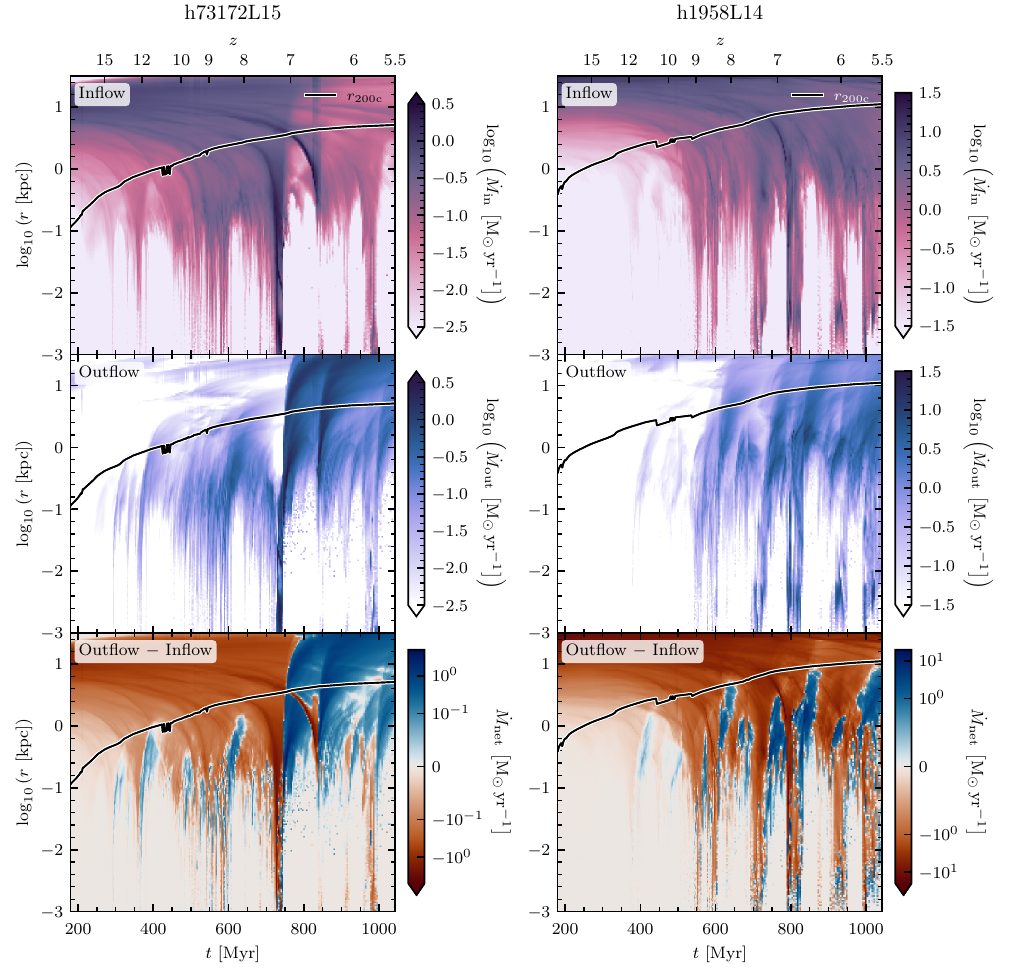}
\caption{As a function of time and radius, mass inflow (top), outflow (middle) and net outflow (i.e. outflow - inflow, bottom)
for the target halo of h73172L15 (left) and h1958L14 (right). 
Note that the colour--scales differ between the two haloes.
We also mark $r_{200\mathrm{c}}$; note that this is calculated on a snapshot by snapshot basis,
so there are occasional discontinuities at early times as the FoF calculation produces slightly different values
when the halo is particularly disturbed. Likewise, some slight discontinuities can be also be seen in the inflow/outflow maps,
typically related to a discontinuous jump in the halo centre and/or bulk velocity as identified by \textsc{subfind}
(see \cref{subsec:definitions}) which we do not attempt to smooth away.
Merging haloes enhance inflow rates as they bring in mass; their trajectories can be seen arcing into the halo in the top panel.
These frequently lead to an enhancement in star formation, which in turn can lead to an outflow event.
For h73172L15, these can lead to very strong starburst--driven outflows that travel large distances.
In the case of h1958L14, the central galaxy is frequently able to drive outflows that are strong enough
to cause the inflow/outflow balance to tip towards significant net outflow within the halo, but never outside.
} 
\label{fig:profile_mdot} 
\end{figure*}

In \cref{fig:subs_flows_1,fig:subs_flows_2} we show time series of SFRs, mass and energy inflow and outflow rates for our target haloes.
The mass and energy flows are those without any cuts on velocity.
The energy inflow/outflow rates are normalised by $u_\star$ such that they have the dimensions of mass per unit time.
In the case of the outflows, this quantity can be directly compared to the SFR to obtain the instantaneous energy loading
just as the mass outflow rate can be compared to the SFR to obtain the mass loading.
Another way of viewing this quantity is that it represents the SFR required to produce the given energy outflow rate
assuming maximal feedback efficiency (i.e. $\eta_E = 1$).

We report the outflow rates through 0.2$r_{200\mathrm{c}}$ and $r_{200\mathrm{c}}$, capturing flows in the
inner halo\footnote{An alternative would be to use a radius related to the stellar properties of the galaxy
e.g. a multiple of the stellar half--mass radius, which is perhaps more relevant to observations of winds, as well as typically being much smaller.
However, this poses a few issues.
The star formation in our galaxies can be very bursty.
This leads to sudden changes in the stellar sizes, which can manifest as an apparent sudden change of inflow/outflow rates
even if they are relatively steady on larger scales.
Additionally, using a very small radius amplifies issues related to the choice of system centre,
leading to substantial noise from snapshot to snapshot.}
and across the halo boundary, respectively.
Across all of our target haloes, there is substantial diversity of outflow behaviour and regulation of star formation,
containing variations of the scenarios presented in \cref{subsec:illustration}.
Blow-out/quenching events are not limited to the lower mass haloes, but they are more common
and can be more catastrophic at lower masses.
For example, our lowest mass target halo, h844537L16 ($M_{200\mathrm{c}} = 10^8\,\Msun$ at z = 5.5),
experienced only one star formation/outflow cycle.
It started forming stars relatively late, just prior to $z = 8$, as it took
some time for gas to be able to collapse into the halo centre to high enough densities.
It formed $1.3\times10^5\,\Msun$ of stars over a 5~Myr period.
The resulting SNe easily unbind the remaining gas, with a sharp spike in
mass and energy outflow rates apparent immediately after the SFR peak
at $0.2r_{200\mathrm{c}}$. The SN energy is very efficiently coupled to the gas,
with the peak in $\dot{E}_\mathrm{out}/u_\star$ close to the peak in SFR.
Examining the rates at $r_{200\mathrm{c}}$, it can be seen that the outflow is
marginally more offset from the SFR peak, owing to the travel time to the halo boundary.
However, the peak $\dot{M}_\mathrm{out}$ is larger than that
in the inner halo, as the outflow has swept up mass.
A corresponding drop in inflow rates is also apparent.
After this event, the halo never manages to reignite star formation before the
end of the simulation.
Reionization prevents the gas from cooling into the halo centre again,
so accreted gas sloshes around the halo for the rest of the simulation.

The inflow peak, SFR peak, outflow peak sequence experienced during
h844537L16's only star formation event is common to many
of our galaxies.
For example, h311384L16 ($M_{200\mathrm{c}} = 4\times10^8\,\Msun$ at z = 5.5)
goes through four of these cycles from around $z = 10$ onwards.
Unlike h844537L16, while these sudden outflow events
do significantly decrease the SFR and inner halo inflow rates,
they never substantially impede inflows on the halo scale.
The temporary cessation of star formation shuts off the feedback energy
driving the outflow, so a short time later inflows into the inner halo
are restored. This leads to another sequence of star formation and outflow generation.

This sequence is not only triggered by processes internal to the halo.
Prior to $z = 8$, the target halo of h73172L15 has a relatively
steady SFR of $\sim10^{-2}\,\Msun$. It then experiences a minor
merger with peak mass ratio $\sim$1:10, when it has $M_{200\mathrm{c}} = 3.9\times10^8\,\Msun$
and $M_\star = 10^6\,\Msun$).
The in-falling system is gas rich and enters alongside a stream of gas,
visible as a slight enhancement in the inflow rate at $r_{200\mathrm{c}}$.
Alongside bringing in new gas, this triggers material already inside the halo
to flow inwards, with a sudden spike of inflow through $0.2r_{200\mathrm{c}}$
and a dramatic suppression of inner halo outflows.
This leads to a corresponding starburst, quenching of star formation
and strong outflow.
Not long afterwards, another merger (this time with mass ratio 1:3) triggers the process again.
This sequence can also be seen in more detail in \cref{fig:profile_mdot},
which shows mass inflow, outflow and net outflow rates as a function of time and radius.
The trajectory of the gas associated with the in-falling objects can be clearly seen,
crossing $r_{200\mathrm{c}}$ around $z = 8$ and 7. The timing of the two major outflow events
can be seen to line up with the inflows reaching the centre of the halo.
They are strong enough to cause net outflow within and outside of the halo
(with the exception of the second merger event).
Another point to take from \cref{fig:profile_mdot}
(as well as \cref{fig:subs_flows_1,fig:subs_flows_2})
is that there is typically gas moving inwards and outwards
within the halo at all times, even if the net flow is predominantly negative.
Only the most extreme outflows fully shut off all inflows.

Returning to \cref{fig:subs_flows_2}, we see that the more massive systems are more frequently able to sustain periods of
relatively constant SFR, rather than being completely dominated by a starburst--quench cycle.
However, even in these cases, the halo gas state is constantly in flux rather than establishing a steady-state CGM.
For example, \cref{fig:profile_mdot} also shows another map of inflows and outflows as a function of time and radius for h1958L14.
The flow at $r_{200\mathrm{c}}$ is essentially always inwards, but within the halo itself the sign of the net mass flow flips frequently,
as mergers can initially enhance inflow rates before triggering enhanced outflows, particularly above $z = 6$.
Below $z = 6$ (the last 100~Myr of the simulation), the map of net outflow is very complex,
set by the balance between contemporaneous escaping outflows and accretion via filaments (see \cref{fig:image_1958_L14}).

\subsection{Population trends} \label{subsec:population_trends}

\begin{figure*}
\centering
\includegraphics{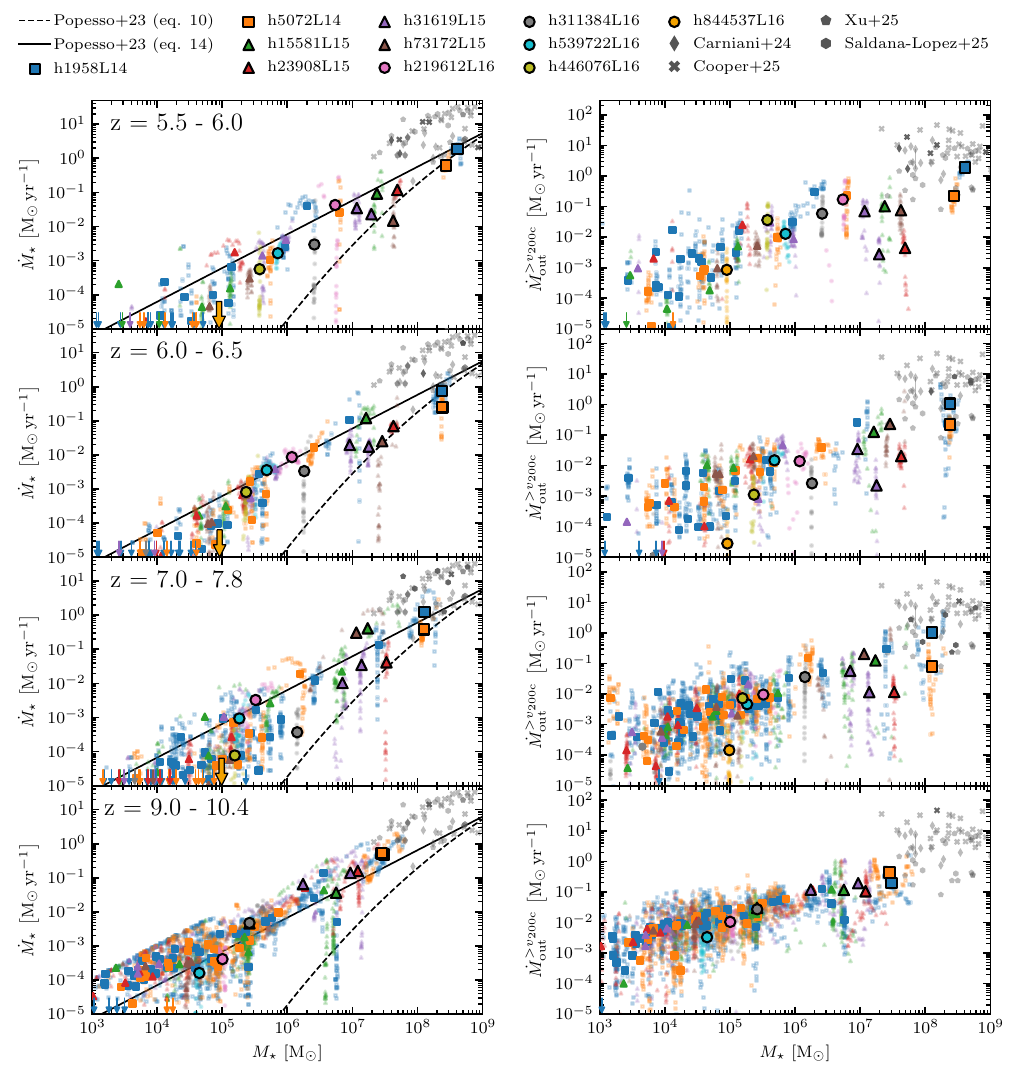}
\caption{SFRs (left) and mass outflow rates (for gas with radial velocities greater than $v_{200\mathrm{c}}$, right)
through $0.2r_{200\mathrm{c}}$
as a function of stellar mass (also within $0.2r_{200\mathrm{c}}$).
Results are shown in time windows of 100~Myr, ending at $z = 5.5$, 6, 7 and 9, from top to bottom.
Time averages over this period are shown with the most opaque, largest symbols.
The target haloes are shown with the largest of these symbols, outlined in black. We also show
all other uncontaminated haloes within the zoom-in region (slightly smaller, no black outline).
Where galaxies fall below the limits of the plot (typically due to a lack of ongoing star formation),
they are indicated with arrows.
The smallest, slightly translucent coloured markers indicate instantaneous measurements for every snapshot
available over the time window.
Note that, particularly evident in the last two rows, there is a maximum SFR that can be achieved for a given
stellar mass, corresponding to forming all the mass in a single 10~Myr window.
For reference, we include (heavily extrapolated) fits to observations of the star forming main sequence from \citet{Popesso2023}, showing their two proposed
forms.
We also show datasets from JWST observations outflows detected in \Halpha or \OIII (see the main text for details,
as well as the strong caveats associated with making this comparison at face value).
Where a galaxy has a measurement in both \Halpha and \OIII, both are shown, connected with a line.
We show observations from all redshifts from the observational sample in every panel; where an observation
falls into the redshift window of the panel, it is indicated with a more opaque marker.
} 
\label{fig:subs_v200_mstar_mout_0p2r200} 
\end{figure*}

We now examine outflow properties across our simulated population.
For this section, we primarily consider outflows after imposing a radial velocity cut at $v_{200\mathrm{c}}$
in order to restrict our analysis to dynamically relevant flows (see \cref{subsec:definitions}),
rather than picking up turbulent ``churning'', particularly close or inside the ISM.
\Cref{app:impact_of_v_200} explores the impact of this cut.
In particular, \cref{fig:subs_allvsv200_mstar_loads_multiz} shows that
including gas below $v_{200\mathrm{c}}$ typically leads to an enhancement in apparent mass outflow rates by
a factor of a few (with no firm mass dependence to this factor);
however, this gas contributes negligible amounts to the energy budget, essentially
trickling over the measurement radius, or being caused by material from mergers ``overshooting''
the central galaxy, rather than being a true outflow.\footnote{Note that a merger overshooting
the central will cause an enhanced inflow followed by an enhanced outflow.
This is easy to distinguish from the inflow--SFR--feedback driven outflow sequence described in
the previous section by examining the energy fluxes. The latter scenario
produces a much higher peak in the energy outflow rate than the preceding
inflow rate (typically by over an order of magnitude), unlike a merger overshoot scenario
where the energy inflow rate peak is comparable or higher than the corresponding outflow peak.
}
We also revisit this issue in \cref{subsec:velocity_and_temperature_structure_of_outflows}.

\Cref{fig:subs_v200_mstar_mout_0p2r200} shows SFRs and mass outflow rates
as a function of stellar mass for our population of galaxies,
broken down into 100~Myr windows ending at $z = 5.5$, 6, 7 and 9.
The stellar mass, SFR and outflow rates are all calculated within/through $0.2r_{200\mathrm{c}}$
(i.e. the inner halo).
We present the target haloes of all our simulations,
as well as all other uncontaminated centrals (we require no low resolution dark matter particle within the host
FoF group or $r_{200\mathrm{c}}$).
Note that the zoom-in simulations
of the largest target haloes
have the largest Lagrangian volumes.
This means they tend to have many low mass uncontaminated haloes
that are not the main target of the simulation,
overlapping with the mass range covered by the target haloes of other zoom-ins.
These points should be interpreted with care as they are not an unbiased population, since their environment is
dominated by the target halo of their simulation; many of them will fall into the
target halo by the end of the simulation or are very close to doing so.
The target haloes, on the other hand, are the dominant object in their vicinity (by construction).

We indicate both quantities time-averaged over the 100~Myr window
(larger, more opaque symbols, with the target haloes being the largest symbols and outlined in black),
as well as instantaneous values measured in every snapshot in the window (the smaller, lower opacity symbols).
Nelson et al. 2026 contains a detailed examination of the
stellar mass--SFR relation in the VESTRAL suite (including the presence and evolution
of a star-forming main sequence), but we also include these quantities in \cref{fig:subs_v200_mstar_mout_0p2r200}
for context (measured in a slightly different manner; in particular, we indicate here the average of multiple 10~Myr timescale measurements).
For a given galaxy, there can be significant scatter in the SFR (evaluated over the preceding 10~Myr)
over the course of a 100~Myr window, often by several orders of magnitude.
This was demonstrated for our target haloes in \cref{fig:subs_flows_1,fig:subs_flows_2}.
The relative burstiness is reduced for the more massive galaxies, particularly at lower redshift.
The scatter between galaxies (as seen in the time averaged points) is not insignificant,
but there is a relatively well defined trend across the population at all redshifts.
We include star forming main sequence observational fits from \citet{Popesso2023} as a reference;
these are extrapolated for $z > 6$ and $M_\star < 10^{8.5}\,\Msun$, which is
most of our sample. They give two functional forms for the fit, both of which diverge considerably
due to our significant extrapolation.
However, the fit given by their eq. 14 appears to have a comparable slope to our simulated galaxies,
as well as a broadly similar normalisation (compared to the scatter in our sample), although our
relation perhaps evolves faster with redshift.
There is also considerable variation in the instantaneous value of $\dot{M}_\mathrm{out}^{>v_{200\mathrm{c}}}$
for the galaxies over the 100~Myr window, again as demonstrated in \cref{fig:subs_flows_1,fig:subs_flows_2}.
Across the population, mass outflow rate increases with stellar mass and, while there is significant
galaxy-to-galaxy scatter, a reasonably well defined sequence is apparent for the most part (albeit
with some outliers).

At this point we introduce some observational data for reference.
JWST has provided a window into the properties of outflows from galaxies in the mass ($M_\star \lesssim 10^9\,\Msun$)
and redshift ($z \geq 5.5$) range covered by the VESTRAL suite.
We cannot emphasise enough that the definition of the various outflow
properties adopted by the observations are very different to those we measure in the simulations;
as noted in \cref{sec:intro} we postpone an apples to apples comparison until our simulations
are fully forward--modelled.
Nonetheless, we included the observations here for face value comparison.
All included observations use rest-frame optical emission lines to identify outflows in projection,
either from \Halpha or \OIII.
The samples cover $z \sim 3 - 9$; we also include the lower redshift data in our figures,
but highlight which observations fall into the relevant redshift range we are considering.
Some of the objects are repeated between samples;
we plot all of them on our figures, without distinguishing duplicates.
Some objects have separate \Halpha and \OIII outflow measurements in the same work; we plot both points
and connect them with a line.
Outflows are modelled by fitting a narrow (systemic) and a broad (outflow component) Gaussian.
The authors adopt various criteria to determine whether an outflow has been detected,
typically a constraint that the outflow component is sufficiently broad and that the
two component fit is sufficiently significant.
Every object in the samples we display has a detected outflow (thus the selection function
is very different from our simulations). We exclude objects that the authors have
flagged as containing an AGN.
The observations come from a variety of JWST programmes; we refer the reader to the
original papers for details.
\citet{Carniani2024} contribute 12 galaxies to our observational data with detected outflows (of 52 examined)
in \Halpha and/or \OIII
with NIRSpec.
\citet{Cooper2025} contribute 34 galaxies with \OIII outflow detections, also with NIRSpec.
\citet{Xu2025} contribute 24 galaxies with \Halpha and \OIII outflow detections from various sources,
using NIRSpec or NIRCam grism.
\citet{Saldana-Lopez2025} contribute 5 galaxies with NIRSpec \OIII outflow detections.

The outflow masses trace warm ionised gas only, with the masses derived from the dust-corrected
broad-line luminosity. An electron density is assumed not measured and differs between the works
(from $n_\mathrm{e} = 350 - 1000\,\mathrm{cm^{-3}}$).
The quoted outflow velocities are arrived at as a combination of the shift of the outflow
component compared to the systemic component ($\Delta v$), plus some contribution of the width of outflow
component ($\sigma$ or the full width half maximum, FWHM).
Mass outflow rates are arrived at by assuming that all of the detected outflow is traversing some distance
$r_\mathrm{out}$ over which the outflow extends, at a velocity $v_\mathrm{out}$
i.e. $\dot{M}_\mathrm{out} = M_\mathrm{out} v_\mathrm{out} / r_\mathrm{out}$.
The radius $r_\mathrm{out}$ is not measured, but is generally assumed to be related to
the effective stellar size of the galaxy, $r_\mathrm{e}$.
We refer the reader to the original papers for details of exactly how each
work defines $v_\mathrm{out}$ and $r_\mathrm{out}$, which can vary by a factor of a few between
authors.

For clarity, in \cref{fig:subs_v200_mstar_mout_0p2r200} (and all subsequent figures that show these observations),
we omit individual errorbars. The quoted statistical uncertainties are typically $\sim0.1-0.3$ dex,
smaller than the object-to-object scatter. Systematic uncertainties from different choices of the value of $n_\mathrm{e}$
and $r_\mathrm{out}$, and the velocity definition between works are typically larger (up to a factor of a few)
and would shift a given observational dataset coherently.

With the strong caveats that we are comparing our simulations and the observations at face value, we note that the SFRs and mass outflow rates of the galaxies in the observational sample
are typically (but not always) higher than our simulated galaxies for a given stellar mass.
It is important, however, to bear in mind that the observational sample has a very different selection function
to our sample; they all have detectable ongoing star formation and a detected outflow.
On the other hand, our zoom-in targets were selected with no regard to detectability in these quantities,
rather representing a comparatively arbitrary selection as a function of halo mass.
We also have only a handful of objects in the mass range of the observations, so our sampling
of the underlying population is likely to be quite noisy.

\begin{figure*}
\centering
\includegraphics{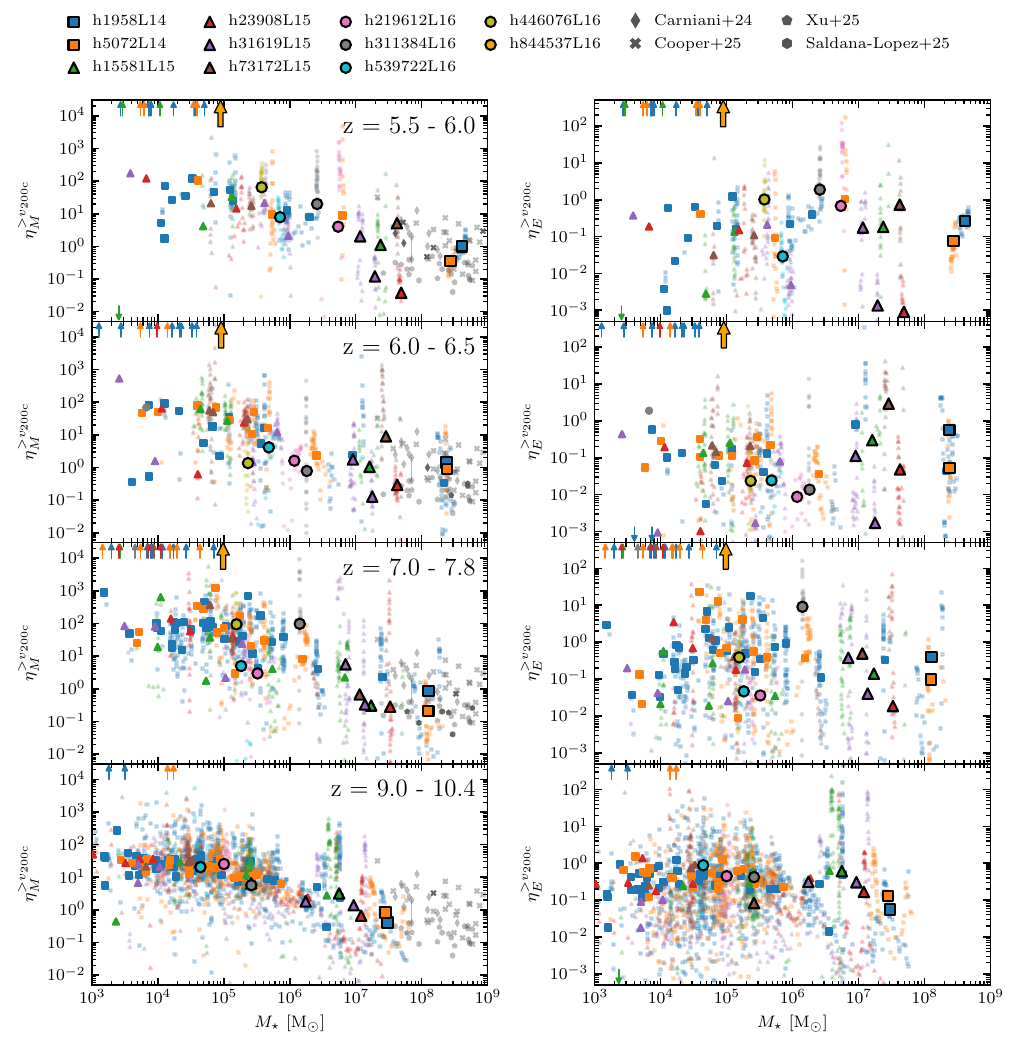}
\caption{Outflow mass and energy loadings (for gas velocities greater than $v_{200\mathrm{c}}$)
through $0.2r_{200\mathrm{c}}$ in 100~Myr windows at various redshifts.
We include instantaneous and time-averaged versions for our target haloes and
other additional uncontaminated haloes in the simulations.
The time averaged loading factors are obtained by averaging the outflow rates and SFRs separately,
then taking their ratio. Symbols are as in \cref{fig:subs_v200_mstar_mout_0p2r200},
including the observational data (see the text for the caveats associated with comparing to this sample).
Simulated data that lies outside the plot limits are indicated with arrows;
this is mostly galaxies with no ongoing star formation, which results in apparent infinite loading factors,
which are not meaningful.
Mass loading factors decrease with increasing stellar mass, but there is no comparable trend in the energy loadings.
The time--averaged energy loadings can exceed unity for some objects, which would appear at face value
to violate energy conservation; we explain this in the main text.
} 
\label{fig:subs_v200_mstar_loads_0p2r200} 
\end{figure*}

\Cref{fig:subs_v200_mstar_loads_0p2r200} shows mass and energy loadings
evaluated at $0.2r_{200\mathrm{c}}$
 for our simulated sample,
in an analogous manner to \cref{fig:subs_v200_mstar_mout_0p2r200}.
Scatter in the instantaneous loading factors over the 100~Myr windows
for a given galaxy is significant, in some cases exceeding four orders of magnitude.
This is at its greatest for the lower mass galaxies which more frequently
experience the starburst--quench--outflow sequence shown in \cref{subsec:time_evolution}.
This can mean that at a given moment in the sequence a galaxy may have a peak SFR but no SNe have
yet exploded to drive the outflow (producing a loading minimum) or many SNe have exploded,
suppressing star formation but driving a strong outflow (producing a loading peak).
We note that catching this effect is particularly dependent on accurately modelling
the delay-time distribution of the SNe.
The scatter in the instantaneous loadings are smaller for the most massive of our systems,
but it can still be comparable to the galaxy-to-galaxy scatter both in the simulated and
observational sample.
With that in mind, where we overlap in stellar mass, our simulated galaxies
generally lie close to the observations, even when they are restricted to the same
narrow redshift window.

The time--averaged mass loading factors reveal a general trend of decreasing mass loading with increasing
stellar mass (with some scatter between objects) at all redshifts,
though it is relatively shallow (we explore this more below).
The mass loading can reach $\sim100$ for our lower mass target haloes.
The most massive galaxies can still sustain time-averaged mass loading factors at or above unity.
However, there is significant scatter object-to-object, with h31619bL15, h23908L15 and h15581L15
frequently having sub-unity mass loading with stellar masses between $10^7 - 10^8\,\Msun$,
despite more and less massive galaxies having larger loadings.

Turning to the energy loading factors, there is also substantial scatter.
The outflows in some galaxies at some times can be relatively energy efficient, with loadings between 0.1 - 1 occurring frequently.
Some of the time-averaged points exceed unity, which would appear to violate energy conservation
(if one continues to assume all the energy comes from SNe).
However, the apparent energy loading can exceed unity in two ways.
Firstly, if the timing of a starburst--driven outflow is such that a substantial portion
of the SFR occurs outside the averaging window but the bulk of the outflow
(offset by the SN delay time and travel time) occurs inside our averaging window,
this leads to an erroneously large loading (note that the opposite can occur, leading to a low loading).
Secondly, energy fluxes through $0.2r_{200\mathrm{c}}$
are not only driven by SNe but by unrelated gas motions (particularly during a merger)
which can contribute to an apparently large energy loading if the SFR itself is low;
this is quite common for the lower mass (i.e. not main target) haloes of the h1958L14
and h5072L14 simulations, which are in relatively dense environment, often falling into
the target halo.
These details aside, one important aspect to note in \cref{fig:subs_v200_mstar_loads_0p2r200}
is that, unlike the mass loadings, there is no obvious trend for the energy loadings
as a function of stellar mass. We will examine this further below.

\begin{figure*}
\centering
\includegraphics{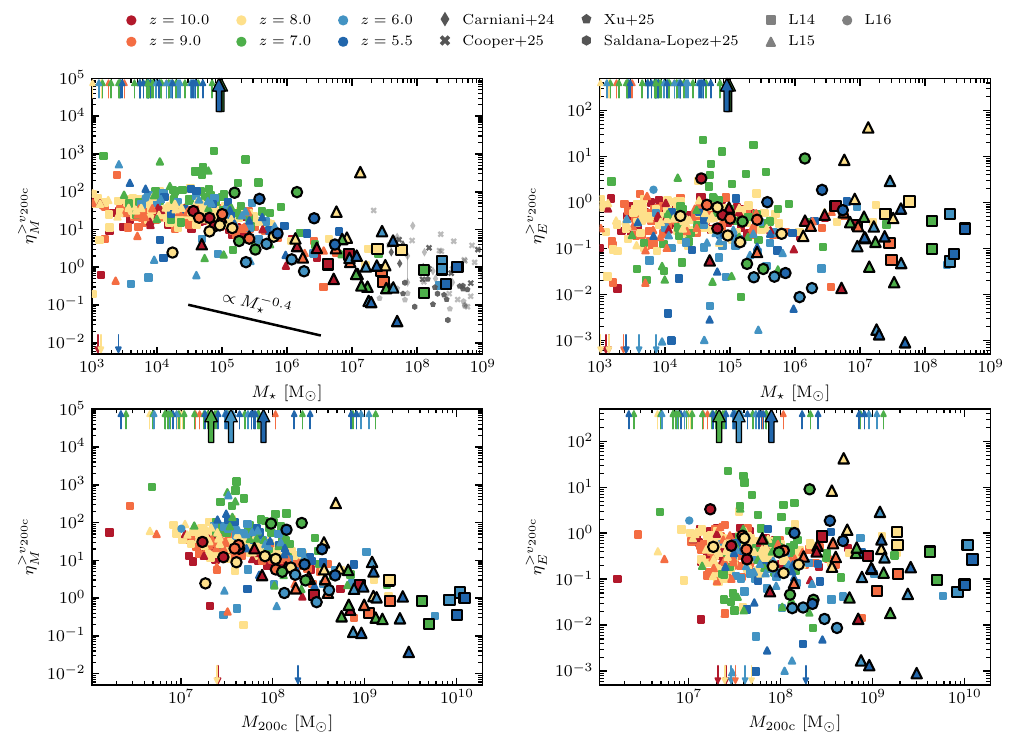}
\caption{Top row: the time--averaged loading factors (over 100~Myr windows) as presented in \cref{fig:subs_v200_mstar_loads_0p2r200}
as a function of stellar mass, with some additional redshifts added, overlaid on the same plot.
We colour the points by redshift, dropping the identification with the individual simulations (though marker shape
still indicates resolution).
Arrows indicate points out of the plot range; for those at the top, these are all
galaxies with no (or essentially no) current star formation, which sends the loading factor to infinity.
The observational sample is also repeated for the mass loadings.
We additionally add a line indicating a slope of $M_\star^{-0.4}$ for reference
to the mass loading panel, to help the reader assess the slope of the relation.
There is no obvious trend for the energy loading factors.
There is no firm trend as a function of redshift.
Bottom row: the same quantities, this time as a function of $M_{200\mathrm{c}}$.
These are provided for reference; the relations are the same, modulo our
stellar mass--halo mass relation.
We only include galaxies with $M_\star > 1000\,\Msun$, as in the top panel.
} 
\label{fig:subs_v200_mstar_loads_0p2r200_multiz} 
\end{figure*}

\begin{figure}
\centering
\includegraphics{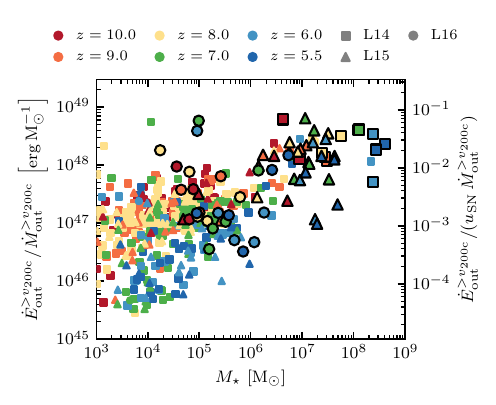}
\caption{Specific outflow energy
through $0.2r_{200\mathrm{c}}$, determined as the ratio of the time--averaged energy outflow rate to the time--averaged mass outflow rate, with the $v_{200\mathrm{c}}$ velocity cut applied.
The time averaging is performed over the 100~Myr preceding a given redshift.
Markers are as preceding figures in this section.
The specific energy is given in physical units (left y-axis) or as compared to the IMF-averaged specific CCSNe ejecta energy,
$u_\mathrm{SN} = 9\times10^{49}\,\mathrm{erg}\,\Msun^{-1}$ (this is distinct from $u_\star$, see the text for details).
With substantial scatter, specific outflow energy increases with increasing stellar mass.
} 
\label{fig:subs_v200_mstar_especific_0p2r200_multiz} 
\end{figure}

In \cref{fig:subs_v200_mstar_loads_0p2r200_multiz}, we compile all the time--averaged data presented in \cref{fig:subs_v200_mstar_loads_0p2r200}
onto the same panels, as well as adding some additional redshifts.
For reference, we also repeat this data as a function of $M_{200\mathrm{c}}$ rather than $M_\star$.
Considering all the data across the various redshifts on an even footing,
the various trends (or lack of trends) remarked upon above are more apparent;
caution should be taken however, since many of the points are correlated,
being related to the same object appearing at every redshift.
The target haloes exhibit a declining mass loading factor
as stellar mass increases (with a few outliers).
The additional haloes (i.e. uncontaminated haloes that are not the main target of a simulation)
follow the same trend above $M_\star \sim 10^5\,\Msun$, but the relationship flattens
out at lower masses.
We note, however, that interpreting the distribution of those points
is troublesome. They generally have lower resolution, coming chiefly from the h1958L14 and h5072L14 simulations,
so their stellar mass and SFRs are not well sampled.
Additionally, they are an unusual sample, as discussed above, being composed largely of objects
that will fall into the larger halo before too long and may be in the process of being stripped.
We also note that this flattening of the relation is not so apparent as a function of $M_{200\mathrm{c}}$.

Turning our attention back to the target haloes, which do not exhibit the flattening,
we may attempt to estimate the slope of the $M_\star$--$\eta_M^{>v_{200\mathrm{c}}}$ relation.
If we treat all the points as independent (which they are not),
ignore points with zero SFR and give all points equal weighting regardless of redshift,
we may fit a power law to the data, $\eta \propto M_\star^{\alpha}$.
Using the Theil-Sen estimator (which is insensitive to outliers) in log-log space,
we estimate the uncertainty by bootstrap resampling over simulations
(since points from the same simulation are not independent)
and quote the the median and 16th-84th percentile range.
We obtain a best fitting slope of $\alpha = -0.43^{+0.07}_{-0.07}$
(Spearman $\rho = -0.67$, $p \approx 9\times10^{-10}$)
with a scatter of $\approx 0.6$~dex about the relation.
Alternatively, an ordinary least-squares (OLS) fit gives a similar slope
of $-0.40 \pm 0.07$ (the quoted uncertainty is the $1\sigma$ standard error of the slope,
assuming independent points).
The trend with $M_{200\mathrm{c}}$ is essentially a combination of
this power law with our stellar mass--halo mass relation (see Nelson et al. 2026),
with the additional nuance that the velocity cut ($v_{200\mathrm{c}}$) is itself a function of halo mass;
in this case the mass loading falls more steeply with halo mass:
$\alpha = -0.70^{+0.13}_{-0.14}$ (Spearman $\rho = -0.70$, $p \approx 8\times10^{-11}$; OLS gives $-0.69 \pm 0.11$).
Trying to assess a trend with redshift is difficult, given the limited sample;
however, we see no significant evolution, when considering the target haloes.
Looking at the additional haloes, particularly for $M_\star < 10^5\,\Msun$,
the mass loading appears to initially rise with decreasing redshift, peaking
at $z = 7$, before falling again. However, as we explained above,
this is a complex sample to decipher, so we do not wish to over-interpret that apparent trend.
Finally, on the mass loadings, given the relatively small sample we have and the repeated use of the same simulations at various redshifts,
we emphasise that slopes quoted above and their uncertainties should be taken as indicative,
rather than a firm prediction.

There is substantial scatter in the energy loadings.
Furthermore, in contrast to the mass loadings, there is no firm trend with stellar mass:
$\alpha = -0.1^{+0.05}_{-0.13}$, $\rho = -0.14$ and $p = 0.26$ (the OLS slope, $-0.09 \pm 0.10$, is likewise consistent with zero).
Fitting as a function of $M_{200\mathrm{c}}$ gives similarly insignificant results.
There appears to be no significant redshift evolution, though again we are limited by our sample size.
Mass loadings which decrease with stellar mass combined with energy loadings that remain flat as a function of mass
implies that, averaging over all outflow components, the specific energy of the outflow, $\dot{E}_\mathrm{out} / \dot{M}_\mathrm{out}$, tends to increase as a function
of stellar mass.
We demonstrate this explicitly in \cref{fig:subs_v200_mstar_especific_0p2r200_multiz},
again for outflows passing through $0.2r_{200\mathrm{c}}$.
This shows the specific outflow energy, applying the $v_{200\mathrm{c}}$ velocity cut.
We take the time--averaged energy outflow rate and divide it by the time--average mass outflow rate.
There is substantial scatter (owing particularly to the scatter in the energy loadings),
but the trend can be seen.\footnote{This trend persists even if the velocity cut is removed.
As shown in \Cref{app:impact_of_v_200},
the energy content is
completely dominated by material moving
faster than $v_{200\mathrm{c}}$, so including slower material simply shifts the specific energy downwards by a factor of a few.}

\Cref{fig:subs_v200_mstar_especific_0p2r200_multiz} shows the specific energy in physical units,
but to aid in interpretation, we also rescale this by the specific energy of the CCSN ejecta, $u_\mathrm{SN}$
(note that this is a different quantity from $u_\star$, as defined in \cref{subsec:definitions}).
This is the total energy produced by CCSNe divided by the total CCSNe ejecta mass, integrating across the IMF.
With our adopted stellar feedback model, all our SNe inject $10^{51}\,\mathrm{erg}$, while
the ejecta mass is a function of progenitor mass and metallicity.
For the metallicity range typically encountered in these simulations,
our adopted stellar evolutionary tables give $u_\mathrm{SN} \sim 9 \times 10^{49}\,\mathrm{erg}\,\Msun^{-1}$,
which is the value we adopt.
An outflow entirely composed of CCSN ejecta (i.e. no additional swept up material)
that has experienced no energy losses (from radiative cooling or deceleration due to gravity)
would have a specific energy equal to $u_\mathrm{SN}$.
The most massive galaxies in the sample have $\dot{E}_\mathrm{out}^{>v_{200\mathrm{c}}} / \dot{M}_\mathrm{out}^{>v_{200\mathrm{c}}}$
through $0.2r_{200\mathrm{c}}$ of several hundredths of $u_\mathrm{SN}$ (a factor of a few lower without the velocity cut).
For galaxies at $M_\star \sim 10^5 - 10^6\,\Msun$, this has dropped by around an order of magnitude (with some outliers).
As mentioned above, this trend is driven primarily by an evolving mass loading factor with essentially constant
energy loading as a function of mass, rather than the lower mass galaxies experiencing greater energy losses.
Based on visual inspection (such as presented in \cref{subsec:illustration}),
it would appear that the more massive galaxies more frequently vent SN bubbles
directly out of the halo with a minimum of entrainment or mixing,
rather than sweeping up the majority of the ISM and inner halo, at least relative to lower mass systems.
This variation would explain the trend.
Its origin could be related to the typical spatio-temporal clustering
of SNe varying with system mass or the relative size of a SN superbubble compared to
the extent of the ISM (i.e. whether a part of the bubble emerges from the ISM before the whole
ISM has been swept away); we leave a detailed study of this phenomenon for future analysis.

\subsection{Outflows escaping the halo}

\begin{figure}
\centering
\includegraphics{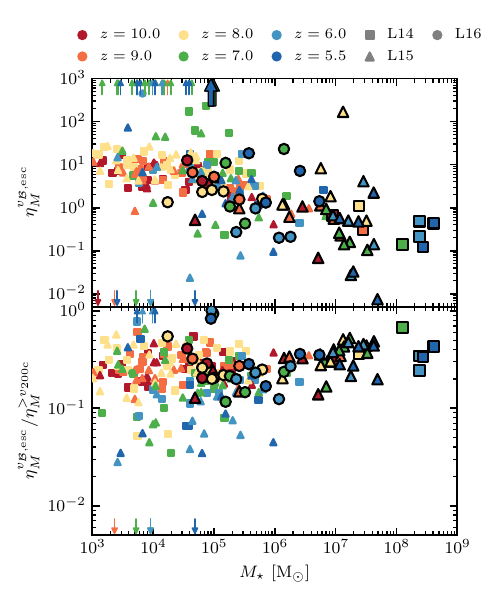}
\caption{Top: Time--averaged mass loading factor (as in \cref{fig:subs_v200_mstar_loads_0p2r200_multiz}) through $0.2r_{200\mathrm{c}}$
as a function of stellar mass, but for gas with $v_\mathcal{B} > v_\mathrm{esc}$
(i.e. capable of escaping to $5r_{200\mathrm{c}}$). This has a generally negative trend.
Bottom: the mass loading factor of this gas compared to that with $v_{r} > v_{200\mathrm{c}}$.
This is typically of the order a few tenths, but rises with increasing stellar mass.
} 
\label{fig:subs_v200_mstar_loads_vesc_0p2r200_multiz} 
\end{figure}

\Cref{fig:subs_v200_mstar_loads_vesc_0p2r200_multiz} again shows the time--averaged
mass loading factor through $0.2r_{200\mathrm{c}}$, but this time only including gas
with $v_\mathcal{B} > v_\mathrm{esc}$ i.e. which is capable of escaping to very large distances
(we chose $5r_{200\mathrm{c}}$).
The general trend of declining mass loading factor with increasing stellar mass is repeated when including
this cut, with a lower normalisation. The majority of points above a stellar mass of $10^6\,\Msun$
have sub-unity mass loading factors (though recall that the same galaxy is repeated at various redshifts).
We can examine what fraction of the total outflow is capable of escaping by comparing to
$\eta_M^{>v_{200\mathrm{c}}}$\footnote{Note that the cut on $v_\mathcal{B} > v_\mathrm{esc}$ is not purely a more restrictive
cut than $v_r > v_{200\mathrm{c}}$. The former can include gas slower than $v_{200\mathrm{c}}$ (but still $v_r > 0$) if it is hot enough.
However, the contribution of this gas to the mass flux is typically small (see \cref{subsec:velocity_and_temperature_structure_of_outflows}).}
(bottom panel).
Generally, $\eta_M^{v_{\mathcal{B},\mathrm{esc}}}$ is a few tenths of $\eta_M^{>v_{200\mathrm{c}}}$, indicating that gas escaping
to large distances is likely to be a (significant) minority of the mass flux (though there are some outliers).
However, above $\sim10^5\,\Msun$, there is a trend for this fraction to increase with increasing stellar mass.
This suggests that while the more massive galaxies have lower mass loading factors through $0.2r_{200\mathrm{c}}$,
of the gas that is part of a significant outflow (i.e. with dynamically important velocities, $v_r > v_{200\mathrm{c}}$),
a larger portion of it will actually escape.
This would accord with the results discussed in the previous section i.e. that more massive galaxies
produce higher specific energy outflows.

\begin{figure}
\centering
\includegraphics{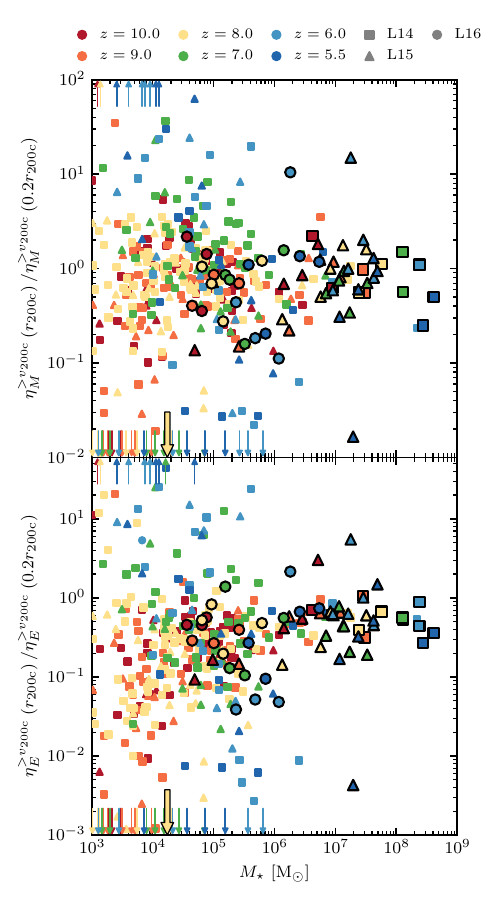}
\caption{A comparison of the time--averaged mass and energy loading factors (as in \cref{fig:subs_v200_mstar_loads_0p2r200_multiz})
for gas with $v_r > v_{200\mathrm{c}}$ as measured at $r_{200\mathrm{c}}$ and $0.2r_{200\mathrm{c}}$.
For most galaxies above $10^6\,\Msun$, the mass loadings at the halo edge are within a factor of two
of the inner halo (both above as well as below).
The distribution is normalised lower for the energy loadings, but a lot of the energy flowing through
the inner halo appears to reach the outer halo.
There is, however, a lot of scatter, particularly at low masses.
} 
\label{fig:subs_v200_mstar_loads_0p2vsr200_multiz} 
\end{figure}

\Cref{fig:subs_v200_mstar_loads_0p2vsr200_multiz} compares mass and energy loadings at $r_{200\mathrm{c}}$ with those at $0.2r_{200\mathrm{c}}$.
Many of the galaxies have comparable
mass loadings at the outer halo as compared to the inner halo.
This suggest that a substantial portion of the mass flowing though $0.2r_{200\mathrm{c}}$
(with $v_r > v_{200\mathrm{c}}$) reaches $r_{200\mathrm{c}}$.
Some galaxies have a larger mass loading at the outer radius; this can occur if
the outflow has swept up halo gas.
There is, however, substantial scatter as well as some extreme outliers.
This stems from a variety of confounding issues. We evaluate the loadings in the same
time--window, so the travel time of the wind can induce offsets that cause an outflow through the inner halo
to not appear in the same window as the outer (and vice versa).
Additionally, mergers add additional complexity to interpreting the mass flows.
However, a more in depth analysis separating these effects is unnecessary for the present work; the main point that
mass fluxes through the outer halo can often be comparable to that through the inner halo stands.
Examining the energy loadings shows a similar picture, albeit normalised down, with the energy loadings
in the outer radius generally being lower than the inner radius.
A substantial fraction of the outflow energy appears to make it to edge of the halo, however,
with the ratio being within a factor of $\sim0.1 - 1$ for most of the target haloes.
As we shall show in the next section, this is primarily as a result of the partition of
energy to different components of the outflow.

\subsection{Velocity, temperature and metallicity structure of outflows} \label{subsec:velocity_and_temperature_structure_of_outflows}

\begin{figure*}
\centering
\includegraphics{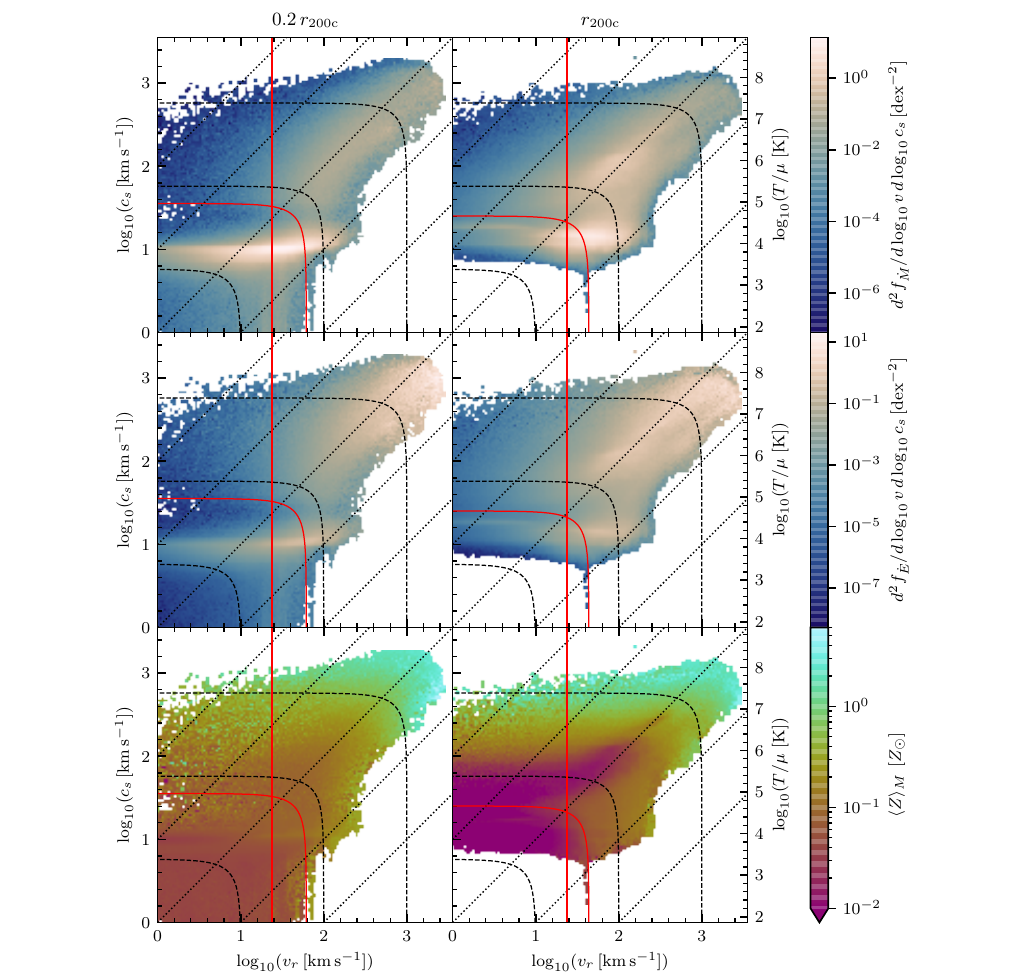}
\caption{For the target halo of h219612L16, we show the outflow through $0.2r_{200\mathrm{c}}$ (left)
and $r_{200\mathrm{c}}$ (right),
time--averaged over the 100~Myr preceding $z = 5.5$, in $v_r$ -- $c_\mathrm{s}$ space
(or equivalently $v_r$ -- $T/\mu$ space, where $\mu$ is the mean molecular weight).
The top and middle rows show the contribution to the total mass and energy outflow rates, respectively.
The bottom row shows the mass--weighted metallicity of the gas.
Dotted, diagonal lines indicate constant $v_r / c_\mathrm{s}$.
Curved, dashed lines indicate constant $v_\mathcal{B}$.
The solid, vertical (red) line indicates $v_{200\mathrm{c}}$, while the solid, curved (red)
lines indicate $v_\mathcal{B} = v_\mathrm{esc}$.
The outflow spans a wide range of velocities and temperatures.
The bulk of the mass flux (at both radii) resides in a component
$\sim10^4\,\mathrm{K}$ moving up to a few hundreds of $\kms$.
However, much of the energy is carried by hot, fast moving gas.
This component is also highly enriched with metals.
} 
\label{fig:histograms_219612_L16_z5.5_tworadii} 
\end{figure*}

\begin{figure*}
\centering
\includegraphics{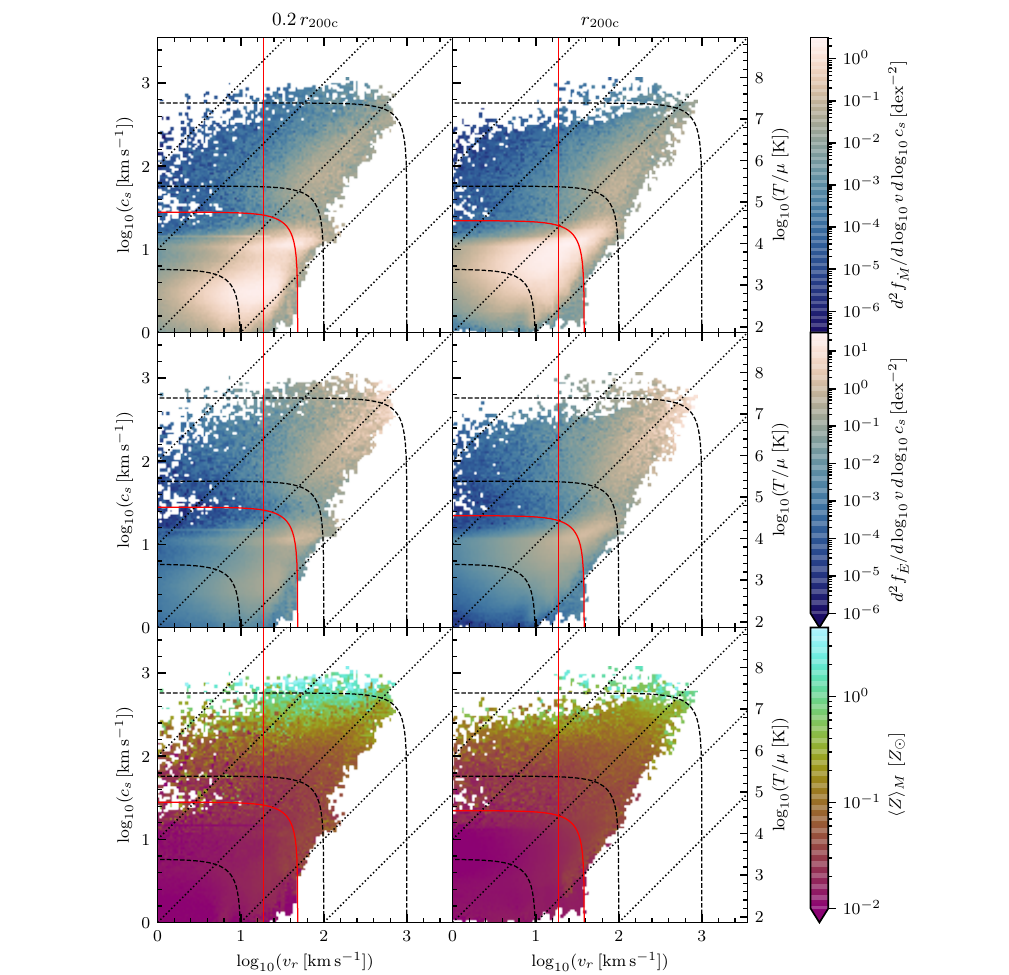}
\caption{
As \cref{fig:histograms_219612_L16_z5.5_tworadii}, but at $z = 8$.
Note that the colour bar ranges for the top two panels differ
from \cref{fig:histograms_219612_L16_z5.5_tworadii},
but we have used the same metallicity range to enable easy comparison.
The distribution of the outflow in $v_r$--$c_\mathrm{s}$ space
is qualitatively similar to the $z=5.5$ case.
However, there is substantially more cold gas in the outflow
at all radii, as well as generally slower material.
Note that the total outflow rate at this time is comparatively lower
(see \cref{fig:subs_flows_1}) and the UV background is low at this
redshift.
} 
\label{fig:histograms_219612_L16_z8.0_tworadii} 
\end{figure*}

\begin{figure*}
\centering
\includegraphics{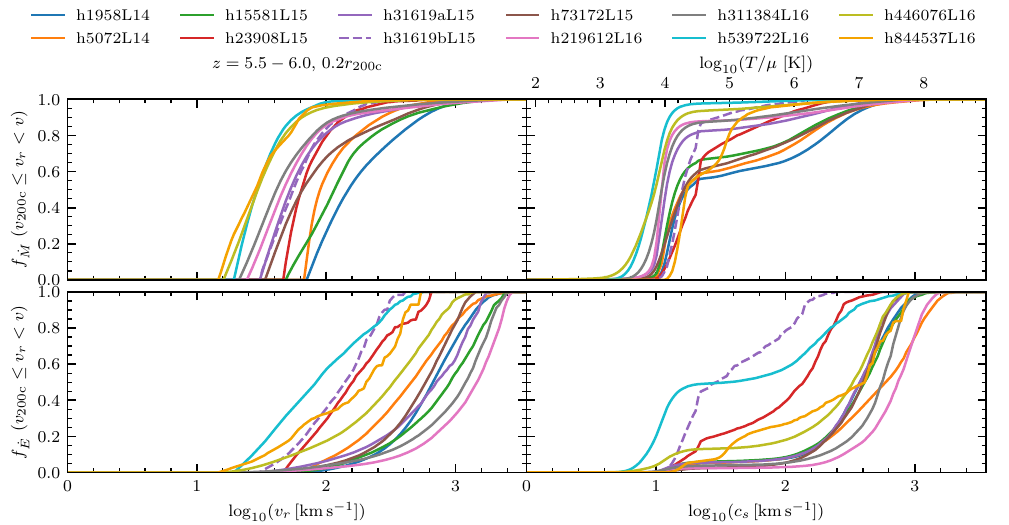}
\caption{Time--averaged over the 100~Myr preceding $z = 5.5$, for all target haloes,
the cumulative contribution to the mass (top) and energy (bottom) outflow rates
through $0.2r_{200\mathrm{c}}$ as a function of radial velocity (left)
or sound speed (or equivalently temperature normalised by the mean molecular weight, right).
Unlike \cref{fig:histograms_219612_L16_z5.5_tworadii,fig:histograms_219612_L16_z8.0_tworadii},
here we have excluded gas with radial velocities below $v_{200\mathrm{c}}$, in order to consider
only material with dynamically relevant motions that might be considered part of a true outflow;
see \cref{fig:cumulative_flux_0p2r200_z5.5_nocut} in \cref{app:impact_of_v_200}
for a version of this figure for all material with $v_r > 0$.
Simulations are ordered in the legend by decreasing $z = 5.5$ halo mass.
Generally, the bulk of the mass flux is carried by gas around $10^4\,\mathrm{K}$,
at range of velocities. However, for the more massive systems, the contribution
of hot gas to the mass flux becomes significant.
The energy flux is dominated by the fastest, hottest gas.
} 
\label{fig:cumulative_flux_0p2r200_z5.5} 
\end{figure*}

In previous sections, we have been studying mass and energy fluxes of the outflows in a monolithic manner.
However, as shown in \cref{subsec:illustration}, the outflowing gas has a range of
velocities and temperatures.
By way of demonstration, \cref{fig:histograms_219612_L16_z5.5_tworadii}
shows the distribution of outflowing gas from the target halo of h219612L16,
time--averaged over the 100~Myr preceding $z = 5.5$,
in radial velocity--sound speed (or equivalently radial velocity--temperature) space.
We show the distribution for all gas with $v_r$ at $0.2r_{200\mathrm{c}}$ and $r_{200\mathrm{c}}$
weighted by its contribution to the total mass and energy outflow rates,
as well as the mass--weighted mean metallicity with a given $(v_r,c_\mathrm{s})$.
The distribution spans several orders of magnitude in both velocity and temperature.

The shape of the distributions are broadly similar to
those reported in idealised, non-cosmological simulations of a comparable resolution
(e.g. \citealt{Fielding2018}; \citealt{Kim2020b}; \citealt{Steinwandel2024},
but note that cosmic rays may modulate this structure, at least in local Milky Way--like galaxies e.g. \citealt{Rathjen2021}; \citealt{Sike2025}).
We will perform a quantitative analysis of these distributions below,
but for now will describe the distributions qualitatively.
A horizontal feature is evident around $\sim 10^4\,\mathrm{K}$ spanning
a wide range of velocities up to a few $100\,\kms$.
This is particularly apparent when weighted by mass flux;
by eye it appears to dominate the mass outflow
at $0.2r_{200\mathrm{c}}$ and, to a lesser extent, $r_{200\mathrm{c}}$.
At $0.2r_{200\mathrm{c}}$, much of this mass loaded feature has velocities below $v_{200\mathrm{c}}$
and only the fastest end of the distribution ($v_r \gtrsim 70\,\kms$)
would escape to large distances from the halo (i.e. $v_\mathcal{B} > v_\mathrm{esc}$).
By $r_{200\mathrm{c}}$, the apparent peak of this component of the distribution has shifted 
to the higher velocity end, such that of the $\sim10^4\,\mathrm{K}$ gas flowing outwards
through the virial radius, most of it exceeds $v_{200\mathrm{c}}$ and much
has $v_\mathcal{B} > v_\mathrm{esc}$ (also helped by the escape velocity being
lower at larger radius).

At both radii, there is a substantial amount of gas hotter than $\sim10^4\,\mathrm{K}$.
This provides the second obvious feature of the distributions,
a high specific energy component very broadly tracing $v_r \approx c_\mathrm{s}$ (with a large scatter),
reaching $T \approx 6\times10^7\,\mathrm{K}$ (for $\mu \approx 0.6$) and several thousand $\kms$.
While not the dominant component, it still contributes non-negligibly to the mass outflow rate.
Its contribution to the mass flux is larger at the outer than the inner halo,
presumably as lower velocity material has failed to make it that far.
Indeed, this component can be largely characterised as having $v_\mathcal{B} > v_\mathrm{esc}$.
The high specific energy component appears to transport the bulk of the outflow energy budget
(we shall show this explicitly below).

We also see a wide range of metallicities in the outflowing gas.
The high specific energy component is substantially enriched,
with metallicity broadly increasing with $v_\mathcal{B}$
(as found in other works, e.g. \citealt{Kim2020b}).
This provides clues to the origin of the high specific energy component;
it is made up of SN ejecta which has had the least interaction with
the ISM of the galaxy, either because the SN bubble has vented or the ISM
has already been completely disrupted (see \cref{fig:image_219612_L16}).
Indeed, the specific energy of the hottest, fastest material
begins to approach appreciable fractions of $u_\mathrm{SN}$.
The metals produced by the SNe driving this material have experienced
a lesser amount of dilution by ambient material, while a high specific energy
is maintained by coupling the SN energy to less mass.
The comparatively high metallicity of this phase, which is easily able to escape
to large distances, has consequences for the enrichment of the IGM.
Gas with $v_\mathcal{B} > v_\mathrm{esc} = 67.2\,\mathrm{\kms}$ makes up only 25 per cent of the total
mass outflow rate, but 55 per cent of the total metal outflow rate.
Taking an even more extreme cut, gas above $v_\mathcal{B} > 1000\,\mathrm{\kms}$
carries only 2 per cent of the total mass flux but 29 per cent of the metal flux.
Kapahtia et al. in prep. explores the resulting IGM enrichment with the VESTRAL suite.

At $r_{200\mathrm{c}}$, the metallicity of the hottest, fastest material is comparable
to its metallicity at $0.2r_{200\mathrm{c}}$ (enriched to multiple solar metallicities).
At lower specific energies, with $v_\mathcal{B} \lesssim 400\,\kms$, the metallicity
is much lower than at the same $(v_r,c_\mathrm{s})$ coordinates at $0.2r_{200\mathrm{c}}$.
This indicates mixing with lower metallicity material.
In particular, for this case, it appears to correspond to swept up halo
gas (see again \cref{fig:image_219612_L16}).
Indeed, there is a particular feature of low metallicity material at 
velocities of the order of $100~\kms$ and temperatures between $10^5 - 10^6\,\mathrm{K}$
which lines up with a similar feature in the mass outflow distribution;
this may be a signature of this swept up gas.
Further analysis with Lagrangian tracer particles would provide a more quantitative analysis,
but is beyond the scope of this work.

\begin{figure*}
\centering
\includegraphics{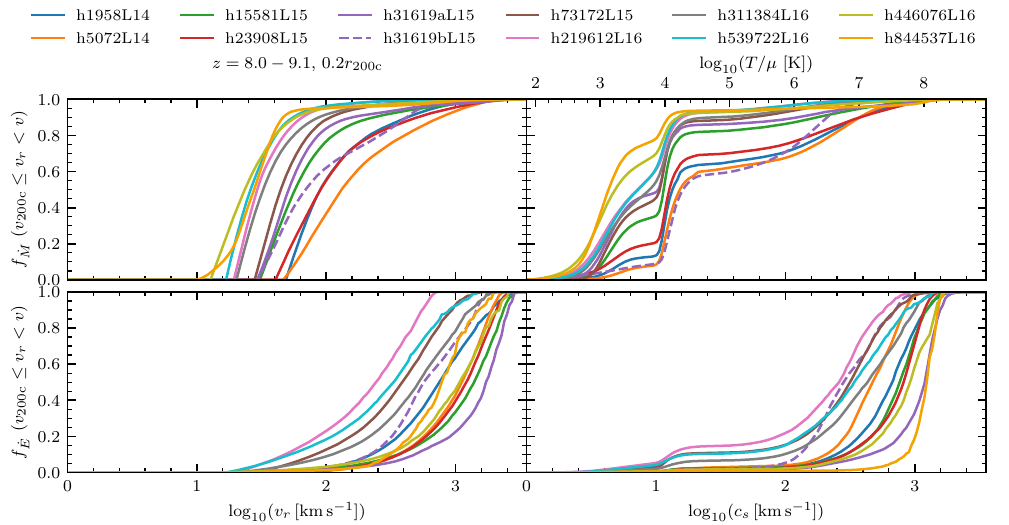}
\caption{As \cref{fig:cumulative_flux_0p2r200_z5.5}, but averaged over the 100~Myr preceding $z = 8$.
The results are qualitatively similar to the $z = 5.5$ picture, but now (prior to the onset of the UV background),
substantial fractions of mass are carried by gas below $10^4\,\mathrm{K}$.
} 
\label{fig:cumulative_flux_0p2r200_z8.0} 
\end{figure*}

Another difference between $0.2r_{200\mathrm{c}}$ and $r_{200\mathrm{c}}$ is the presence
of substantial amounts of gas colder than $10^4\,\mathrm{K}$ in the former,
while this is absent in the latter.
Even at the inner radius, this material does not dominate the mass flux,
very little of it exceeds $v_{200\mathrm{c}}$ or $v_\mathrm{esc}$.
There are several possible explanations for its absence at the virial radius:
the cold gas simply has too low a velocity at the outset to reach that far
and was not efficiently entrained; the material was heated by interaction or mixing
with the warmer phases; or, the material was photo-heated by the UV background.

The latter argument is supported by examining the outflow distributions
prior to the onset of a significant UV background just prior to $z = 7$
\citep[recall we adopt][]{Faucher-Giguere2020}.
\cref{fig:histograms_219612_L16_z8.0_tworadii} displays them, also for h219612L16,
at $z = 8$ (again, averaged over the preceding 100~Myr).
At this time, the galaxy is driving relatively weak outflows which are significantly
subdominant to inflows at all radii (see \cref{fig:subs_flows_1}),
unlike the $z = 5.5$ case, which is going through a period of starburst--driven
blow--out.
The qualitative features are still present, that of a cool mass--carrying
component, with an enriched, high specific energy component that carries much of the energy.
However, unlike the $z = 5.5$ case, there is a substantial amount of mass being
carried at temperatures below $10^4\,\mathrm{K}$ at all radii.
This may be a consequence of the weaker outflow driving, but it also seems
likely that the lack of a UV background is the main culprit.
We emphasise, however, that the treatment of photoionization in diffuse
gas is only captured in a highly approximate way by the current configuration of the \textsc{Imladris}
model used in the VESTRAL suite.
Photoionization from sources within the galaxy (i.e. massive stars)
is only treated with a local (anisotropic) Str{\"o}mgren approximation
scheme, limited to 50~pc from the source.
The only other source of photoionization is the spatially uniform, time--varying,
UV background (with shielding approximations).
A detailed analysis of the temperature and ionization structure of cold/cool
gas requires better radiative transfer modelling; we intend to do this in post-processing
in future work.

Having looked at the distribution of the outflow material in $(v_r,c_\mathrm{s})$ space,
in \cref{fig:cumulative_flux_0p2r200_z5.5} we integrate over each of the dimensions in turn
to compare all target haloes on the same figure, time--averaging over the 100~Myr preceding
$z = 5.5$. We show the cumulative contribution to the mass and energy outflow rates through
$0.2r_{200\mathrm{c}}$ as a function of radial velocity or sound speed (equivalently $T/\mu$).
Unlike \cref{fig:histograms_219612_L16_z5.5_tworadii}, we first exclude
material with $v_r < v_{200\mathrm{c}}$ as a working definition of dynamically important gas motions,
identifying a ``true'' outflow component (as in preceding subsections).
This has the downside of slightly complicating the interpretation of the velocity distributions in particular,
as the lowest velocity is by definition $v_{200\mathrm{c}}$, which scales with system mass.
For reference, \cref{fig:cumulative_flux_0p2r200_z5.5_nocut} in \cref{app:impact_of_v_200}
duplicates this figure without the velocity cut.

Broadly, the trend shown in \cref{fig:histograms_219612_L16_z5.5_tworadii} for halo h219612L16
is repeated across all haloes: the mass outflow rate is dominated by slower and cooler material
than the energy outflow rate, which is generally dominated by the fastest, hottest gas.
A wide range of velocities are apparent and while the distributions have broadly the same shape,
they are significantly offset from each other.
Interpreting the trend with system mass is complex, as not all galaxies are driving strong winds
during the time--window analysed. However, with a few outliers, there is a general trend
for the distributions of more massive galaxies to be offset to higher velocities
(this persists when removing the $v_{200\mathrm{c}}$ velocity cut, see \cref{fig:cumulative_flux_0p2r200_z5.5_nocut},
albeit in a less clear--cut manner).
The bulk of the mass flux is carried by gas at temperatures around $10^4\,\mathrm{K}$.
However, for the more massive systems, there is a pronounced tail to higher temperatures such
that significant fractions of mass are carried by hot gas.
For example, for haloes h73172L15, h15581L15, h5072L14 and h1958L14, 20 to 30 percent of the mass outflow
rate (for $v_r > v_{200\mathrm{c}}$) is contributed by gas hotter than $10^6\,\mathrm{K}$.

\Cref{fig:cumulative_flux_0p2r200_z8.0} shows the same analysis as \cref{fig:cumulative_flux_0p2r200_z5.5}, this time at $z = 8$.
Qualitatively, the picture is the same with regards to low and high specific energy outflow components dominating
the mass and energy outflow rates, respectively.
Again, the more massive systems tend to have a large fraction
of the total mass flux in the form of hot gas.
However, we can also see the increased presence of cold ($T \lesssim 10^4\,\mathrm{K}$)
gas in the outflows, particularly in lower mass systems
(though this trend may be overemphasised by the evolution of $v_{200\mathrm{c}}$ and $r_{200\mathrm{c}}$ with mass).
This difference appears to be driven by the lack of a significant UV background
at this redshift, as remarked upon above. 

\begin{figure*}
\centering
\includegraphics{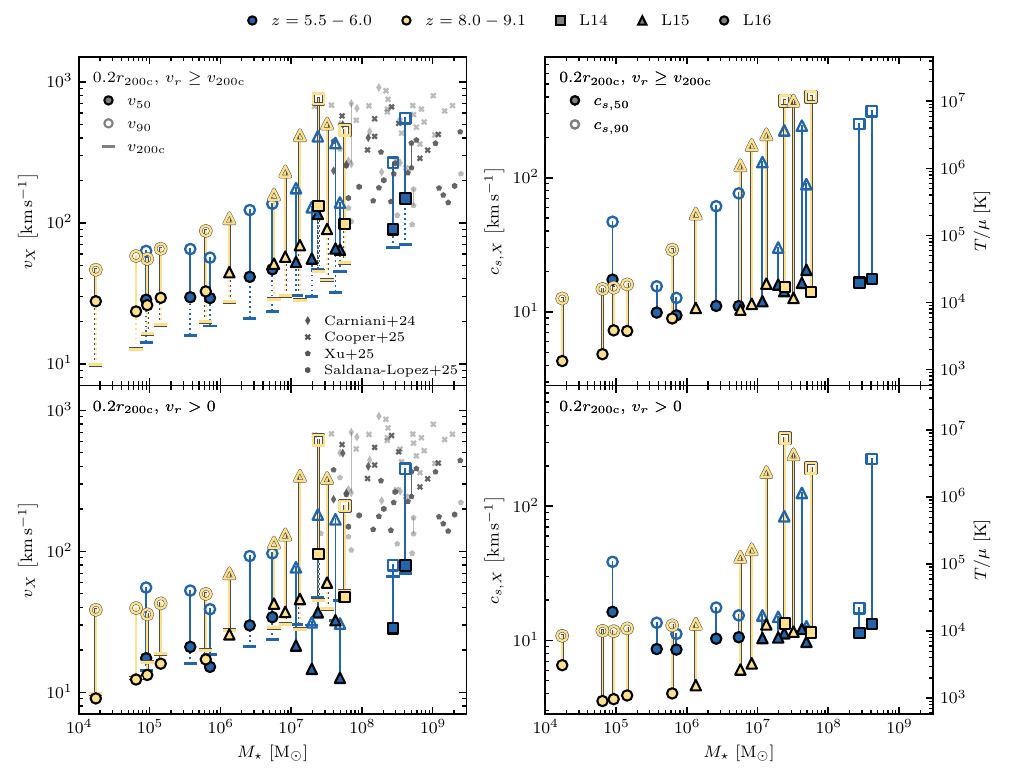}
\caption{Left: for all target haloes, time--averaged over the 100~Myr preceding $z = 5.5$ and 8,
the velocity below which 50 per cent ($v_{50}$) or 90 per cent ($v_{90}$) of the total
mass outflow rate is carried, as a function of stellar mass.
The top panel begins integrating upwards from $v_{200\mathrm{c}}$ (which is also marked),
while the bottom panel includes all gas with $v_r > 0$.
We see that $v_{50}$ and $v_{90}$ generally increase with increasing stellar mass.
We include the outflow velocities, $v_\mathrm{out}$, from the observational sample,
with those that fall into the redshift window shown in a darker shade.
Note that these velocities are derived in a very different way to our simulation points
shown here (see the main text), so are included only as a broad point of reference.
Right: As the left panels, but indicating the sound speed (or equivalently mean molecular weight normalised temperature)
below which 50 or 90 per cent of the mass outflow rate is carried.
The top panel excludes gas with $v_r < v_{200\mathrm{c}}$, but there is no sound speed cut.
The bottom panel includes all gas with $v_r > 0$.
$c_{\mathrm{s},50}$ and $c_{\mathrm{s},90}$ also increase with
stellar mass (i.e. a larger proportion of the mass flux is being carried at high temperatures).
} 
\label{fig:vfrac_csfrac_mdot_mstar_0p2r200} 
\end{figure*}

\Cref{fig:vfrac_csfrac_mdot_mstar_0p2r200} collapses this
data further, allowing us to more clearly examine the trends as a function of stellar mass at
$z = 5.5$ and 8.
We plot the velocity below which 50 ($v_{50}$) and 90 per cent ($v_{90}$) of the total
mass outflow rate is contributed. We show this both in the presence and absence of the $v_r > v_{200\mathrm{c}}$
cut. We also mark $v_{200\mathrm{c}}$ for reference.
Likewise, we show the contribution of sound speed (or equivalently $T/\mu$) to the mass outflow
rate at the 50th and 90th percentiles.
At both redshifts, including only the gas with $v_r > v_{200\mathrm{c}}$, we see that both $v_{50}$
and $v_{90}$ tend to increase as a function of stellar mass (with some slight scatter
as some galaxies are driving a strong wind at the time, whereas others are not).
Of course, the lower bound of the integration ($v_{200\mathrm{c}}$) is tending to increase
with mass, which may provide some of the trend.
However, at $z = 8$, even including all outward moving gas,
the trend still persists in both $v_{50}$ and $v_{90}$.
It is less clear cut at $z = 5.5$, with the mass outflow rates of haloes h31619bL15, h23908L15 and h5072L14
all being significantly dominated by material moving slower than $v_{200\mathrm{c}}$; these objects then
weaken the apparent relation. That said, it is important to note that h31619bL15 and h23908L15 are essentially not driving
outflows at $z = 5.5$ (over an order of magnitude lower mass loading than their nearest neighbours
in stellar mass and a factor 100-1000 lower energy loadings), which likely explains
why they are outliers on this plot.

We included the reported $v_\mathrm{out}$ from the observational sample
in \cref{fig:vfrac_csfrac_mdot_mstar_0p2r200}.
This is a somewhat different velocity, a combination of the outflow emission component's offset from the systemic velocity
and some multiple of the width of the component, emission weighted.
This contrasts with our $v_\mathrm{50}$ and $v_{90}$, which relate to
the distribution of total mass outflow rate, rather than anything related directly to emission.
The observed $v_\mathrm{out}$ is also a projected measurement, which is assumed (albeit not demonstrated)
to originate from scales comparable to the size of the stellar distribution;
this is typically much smaller than $0.2r_{200\mathrm{c}}$.
Despite the differences, this observational $v_\mathrm{out}$ is useful as an indication
of the magnitude of the velocities probed by the observations.
There is large scatter in both the observations and our simulations,
but it can be seen that for the stellar mass range that our galaxies overlap (or are near)
the observations, our $v_{50}$ and $v_{90}$ often bracket the observations,
when the $v_{200\mathrm{c}}$ cut is applied.
They are generally lower when including all outflowing material,
but the former is likely a better comparison to the observations, which
are considering the distinctly identifiable outflow component.
A comparison beyond the qualitative will have to wait until
we have forward modelled the simulations
and can compare emission line profiles directly.

Turning to the sound speed (temperature) distributions, there is an equivalent trend at $z = 8$
for both $c_{50}$ and $c_{90}$ to increase with stellar mass, both including or omitting the $v_r > v_{200\mathrm{c}}$
cut.
Applying the velocity cut, the majority of the mass outflow rate is carried by gas with $T/\mu \lesssim 10^4\,\mathrm{K}$
 for our galaxies with $M_\star < 10^7\,\Msun$.
Sound speed is even lower when the velocity cut is removed, but this includes a large amount of very slow
moving gas.
There is an indication of a trend of increasing $c_{50}$ and $c_{90}$ with stellar mass at $z = 5.5$,
but it is perhaps less obvious, particularly when removing the velocity cut.
The large amounts of cold gas contribution to the outflow is absent, likely due to the UV background active
at this redshift.

\begin{figure}
\centering
\includegraphics{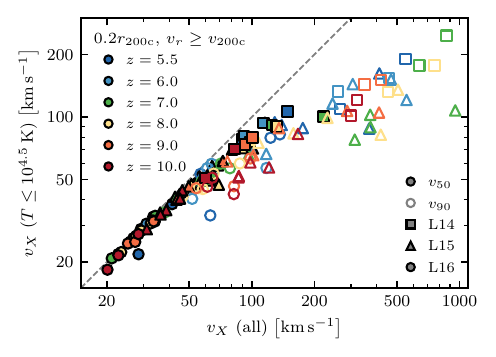}
\caption{For all of the target haloes, time--averaged over the 100~Myr preceding a given redshift,
the velocity below which 50 per cent ($v_{50}$) or 90 per cent ($v_{90}$) of the total
mass outflow rate through $0.2r_{200\mathrm{c}}$ is carried, excluding gas moving slower than $v_{200\mathrm{c}}$.
The x-axis is the $v_{50}$ and $v_{90}$ calculated from gas of all temperatures,
while the y-axis only includes gas with temperatures below $10^{4.5}\,\mathrm{K}$.
As the velocity increases, the points fall below the one-to-one line, particularly
for $v_{90}$.
This trend is also true when removing the $v_{200\mathrm{c}}$ cut (see \cref{fig:vfrac_cool_vs_all_0p2r200_multiz_nocut}).
The systems with the highest wind velocities (which tend to be those with
the highest stellar masses) place a larger fraction of the total mass outflow rate 
into a component hotter than $2\times10^4\,\mathrm{K}$.
This hot component is also the fastest moving gas,
such that $v_{50}$ or $v_{90}$
calculated from the cool gas alone are biased downwards.
} 
\label{fig:vfrac_cool_vs_all_0p2r200_multiz} 
\end{figure}

In \cref{fig:vfrac_cool_vs_all_0p2r200_multiz}, we plot $v_{50}$ and $v_{90}$ through $0.2r_{200\mathrm{c}}$
for all target haloes at various redshifts, comparing the value obtained from gas of all temperatures
to that obtained only from cool gas ($10^{4.5}\,\mathrm{K}$).
The figure uses the values of $v_{50}$ and $v_{90}$ excluding gas moving slower than $v_{200\mathrm{c}}$,
but a version including all outflowing gas can be found in \cref{fig:vfrac_cool_vs_all_0p2r200_multiz_nocut};
it gives broadly similar results.
The figure confirms what was implied by previous figures in this section:
the systems that produce the fastest outflows (which tend to be the more massive systems)
also place a larger fraction of their mass into hot gas, which is also
the fastest moving.
Thus, $v_{90}$ (and to a lesser extent $v_{50}$) calculated from the cool gas alone
becomes increasingly biased down with respect to
the equivalent calculated from gas of all temperatures.
For example, $v_{90} \sim 200\,\mathrm{kms}$ from all gas yields $v_{90} \sim 100\,\mathrm{kms}$
from the cool gas alone.
$v_{90} \sim 500 - 1000\,\mathrm{kms}$ from all gas gives $v_{90} \sim 100 - 200\,\mathrm{kms}$
from the cool gas.

Given our limited sample, it is difficult to tell the exact functional form of the offset
i.e. whether $v_{90}$ (or $v_{50}$) derived from the cool gas asymptote to some maximum value.
The exact mechanism driving the trend is unclear at this stage.
The more massive systems that drive the fastest outflows could be more prone
to venting SN (super)bubbles, thus coupling proportionally less of the energy budget to the cooler gas.
Alternatively, the trend could arise from the efficiency with which
cool gas can be accelerated without being destroyed via mixing or heating.
On the latter issue, it is of course possible that resolution effects
play a role, since the more massive systems are currently only available at a coarser
resolution in our suite.
However, it can be seen from \cref{fig:vfrac_cool_vs_all_0p2r200_multiz}
that the trend persists at all resolutions, even if the velocity range
is not covered by all resolutions.
Additionally, \Cref{app:impact_of_resolution} demonstrates the lack of a significant
trend with resolution as far as total loading factors are concerned.

\begin{figure}
\centering
\includegraphics{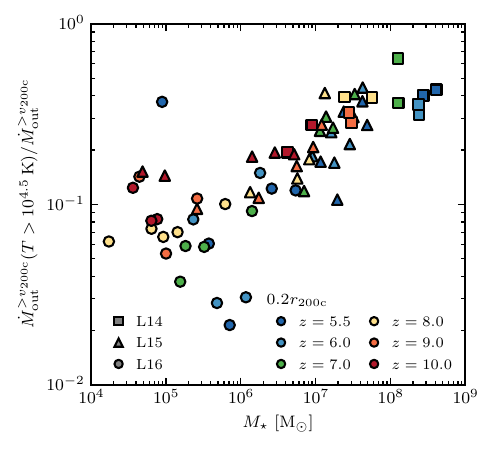}
\caption{The fraction of the mass outflow rate (for gas moving faster than $v_{200\mathrm{c}}$) through
$0.2r_{200\mathrm{c}}$ carried by gas hotter than $10^{4.5}\,\mathrm{K}$ for the target haloes at various
redshifts. Each point represents a time--average over the 100~Myr preceding a given redshift.
While there is considerable scatter at lower stellar masses, due to prevalence of blow-out
events, above $M_\star \sim 10^6\,\Msun$, the fraction increases approximately as $M_\star^{0.3}$.
} 
\label{fig:hotfrac_mstar_0p2r200_multiz} 
\end{figure}

Finally, in \cref{fig:hotfrac_mstar_0p2r200_multiz} we further reduce the outflow phase-structure data,
showing the relationship between stellar mass and the fraction of the mass outflow rate
carried by gas hotter than $10^{4.5}\,\mathrm{K}$ across a range of redshifts.
This temperature cut is somewhat arbitrary, but is intended as a crude proxy
for the sensitivity of the rest--frame optical emission line outflow tracers.
A more rigorous analysis would properly emission--weight the simulated outflows.
However, it serves to give an intuition as to the mass flux carried by hot gas across the population.
We also find the results are relatively insensitive to factors of a few increases in this
temperature cut, due to the shape of the temperature distribution (see \cref{fig:cumulative_flux_0p2r200_z5.5,fig:cumulative_flux_0p2r200_z8.0}).
There is substantial scatter in the relation at low stellar masses, because such systems
are dominated by blow-out events that are very short lived.
However, above $\sim10^6\,\Msun$, there is a clear rising trend.
Depending on the exact choice of minimum stellar mass to be included in the fit
and noting the caveat that the points are not independent (i.e. the same system appears
on the plot at multiple redshifts), the mass fraction increases approximately as $M_\star^{0.3}$,
with a normalisation around 40 per cent at $M_\star \sim 10^8\,\Msun$.
In \Cref{app:the_cold_gas_fraction_of_outflows}, we make a similar analysis of the
contribution of cold ($T < 5000~\mathrm{K}$) gas to mass outflow rates,
but find that we are likely highly sensitive to approximations in our treatment of the
photoionization and photoheating of diffuse gas, so refrain from drawing any firm conclusions.

\subsection{The evolution of the baryon fraction}

\begin{figure}
\centering
\includegraphics{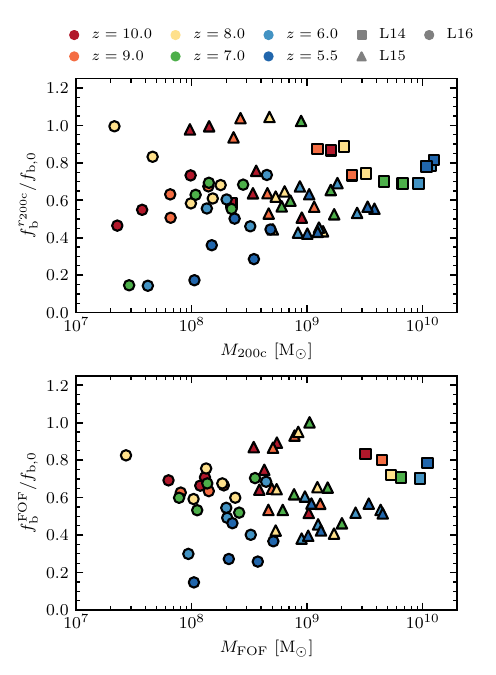}
\caption{The baryon fraction of all target haloes at various redshifts,
normalised to the cosmic baryon fraction.
Note that haloes are typically highly non-spherical, particularly at low masses, high redshifts and during mergers;
as an alternate definition the bottom panel gives the baryon fraction according to FoF membership.
At $z \geq 7$, there is no strong mass or redshift trend in the baryon fraction of the target haloes,
with $f_\mathrm{b} / f_{\mathrm{b},0}$ spanning $\sim0.5$ - 1.
This starts declining at lower redshifts, with haloes less massive than a few $10^9\,\Msun$ experiencing
a sharp drop.
} 
\label{fig:subs_m200_fbar_multiz_inst} 
\end{figure}

\Cref{fig:subs_m200_fbar_multiz_inst} shows the baryon fraction of our target haloes at various redshifts, normalised to
the cosmic baryon fraction, $f_{\mathrm{b},0} = 0.1573$
(the value originating from our adopted \citealt{PlanckCollaboration2016} cosmology).
The top panel calculates this from gas inside a radius of $r_{200\mathrm{c}}$.
At $z \geq 7$ there is no strong trend of the baryon fraction either as a function of mass or redshift.
The ratio $f_\mathrm{b} / f_{\mathrm{b},0}$ spans 0.4 - 1.05, with a median of 0.68.
We also try an alternate definition, based on FoF membership, to correct for particularly aspherical or disturbed haloes.
This gives comparable results.
After $z = 7$, the baryon fraction of haloes lower in mass than a few $10^9\,\Msun$ begins to decline, particularly at
the lower mass end.

\begin{figure}
\centering
\includegraphics{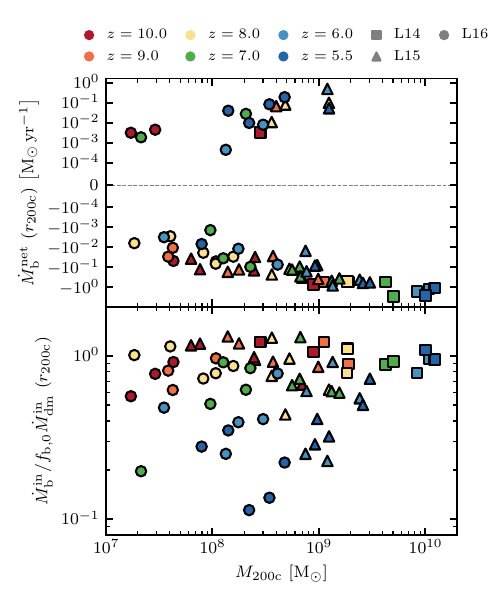}
\caption{Top: The net baryonic outflow rate (i.e. outflow minus inflow rate) through $r_{200\mathrm{c}}$ for our target haloes,
averaged over the 100~Myr preceding the given redshift. 
Note that stars contribute less than one per cent to all baryonic inflow and outflow rates shown here, but are included for consistency.
The net baryon flow is predominantly inwards for most haloes at most times, with a limited number of exceptions.
Bottom: the baryon inflow rate compared to the cosmic baryon fraction
normalised dark matter inflow rate i.e. a measure of baryonic inflow efficiency.
Below $z = 7$, the inflow efficiency drops significantly for haloes below a few $10^9\,\Msun$.
} 
\label{fig:subs_netout_r200_multiz.pdf} 
\end{figure}

To understand what is driving this evolution of the baryon fraction, we examine the baryon flows (which are overwhelmingly gas)
into and out of the haloes. The top panel of \cref{fig:subs_netout_r200_multiz.pdf} shows the net baryon outflow rate
(i.e. outflow minus inflow) for the target haloes at various redshifts, time--averaged over the preceding 100~Myr.
For $z \geq 7$, most haloes are experiencing net inflow, apart from occasional periods of significant net ejection
(see also \cref{fig:subs_flows_1} and \cref{fig:subs_flows_2}).
At lower redshifts, several of the haloes below a few $10^9\,\Msun$ have entered net outflow, but not all.
Nonetheless, the baryonic fraction of these haloes essentially all decline over this period.
The lower panel of \cref{fig:subs_netout_r200_multiz.pdf} sheds some light on this.
Here, we show the baryonic inflow efficiency; this is the ratio of the baryonic to dark matter inflow rates,
normalised by the cosmic baryon fraction.
Above $z = 7$, most haloes accrete at a rate close to the cosmic accretion rate.
This starts declining significantly at lower redshifts for all but our most massive haloes.
This seems to indicate that the declining baryon fraction is driven primarily by a prevention
of baryons entering the halo, rather than baryons being expelled.

The timing of this transition in accretion behaviour is similar to the rise of our adopted (spatially uniform)
UV background. In addition to the inflow rates changing, the temperature of the inflows
is substantially different.
At $z = 8$ and above, we find that $\sim60-100$ per cent of the mass inflow rate is carried by gas below $8000\,\mathrm{K}$.
By $z = 6$ and below, this cold accretion channel has essentially disappeared in all haloes,
with $\sim80-100$ per cent of the inflow carried by gas hotter than $8000\,\mathrm{K}$
(of which typically only $\sim1-10$ per cent is hotter than $2\times10^4\,\mathrm{K}$).
The haloes with declining baryon fractions have virial temperatures close to
the temperature of the lower redshift accreting gas, so gas cannot efficiently collapse
into the halo.
This picture is consistent with typical quotes of a UV background filtering mass scale at these redshifts
\citep[e.g.][]{Gnedin2000,Okamoto2008,Noh2014}.
We emphasise, however, that most of our systems (lying in this transitional mass range)
are not quenched by reionization.
The gas accretion rate drops significantly, but is not entirely removed.
More importantly, most of the systems
have a significant gas supply in place, both in the halo
and the ISM itself, which is not significantly impacted by the UV background heating.
However, stellar feedback driven outflows can work together with the UV background
if the former dramatically impacts the gas reservoir.
For example, the target halo of h844537L16 has a blow-out event
around $z = 8$ that clears out much of the halo.
By the time accretion might have been restored, the UV background has heated
the gas and the galaxy does not form another star.
On the other hand, h539722L16 (which is only slightly more massive)
retains gas in its halo as the UV background ramps up,
resulting in ongoing star formation to the end of the simulation
even as the inflows through $r_{200\mathrm{c}}$ decline.

\section{Discussion} \label{sec:discussion}
\subsection{Comparison to observations} \label{subsec:obs_discussion}

As we described in \cref{subsec:population_trends},
the outflow properties we report in this work are
somewhat tenuously related to those defined and measured in
the JWST observations e.g. the difference between measuring mass flux through
a shell versus estimating mass outflow rates from the offset and
width of emission line components from ionized gas.
A full and fair comparison between the observations and the simulations
requires forward--modelling the simulations, which is our goal
for future work.
In addition to the differences in the quantities reported,
we also note that our samples of galaxies
are likely mismatched;
many of ours are at lower stellar masses
than those of the observational sample.
Where we do overlap in mass range, we tend to have lower SFRs.
The observational sample was necessarily selected for those
galaxies which have detectable outflows (in \Halpha and/or \OIII),
as well as detectable SFRs, out of typically an order of magnitude
more galaxies in their surveys than we have simulations;
it was therefore always unlikely that we would find
particularly close matches.
With these caveats in mind, taking a face-value comparison,
we generally find comparable mass-loading factors to the observations as
a function of stellar mass (when compared to the scatter in both the observations and simulations),
as well as comparable velocities.
A more detailed comparison must wait until we have properly mocked observations,
but we can use our simulations to illustrate a few constructive points
raised by the observations.

It appears that outflows are more common for galaxies with
elevated SFRs \citep[e.g.][]{Carniani2024,Xu2025,Saldana-Lopez2025};
we have not yet characterised this in our simulations in terms of a main
sequence offset; this is complex as our small number of galaxies means
that a starbursting galaxy has a strong lever arm to essentially redefine our main sequence.
Nonetheless, this accords with our qualitative finding that the strongest outflows
are preceded by starbursts, often themselves driven by periods of enhanced inflow (often associated with mergers).
This, however, is also a question of timing and the timescale to which an SFR tracer is sensitive;
we find that the SFR can evolve substantially on short timescales in the presence of a strong outflow.
In particular, our ``instantaneous'' mass loading factors (comparing the current mass outflow rate to the 10~Myr averaged SFR)
can sometimes span a dex over the course of an outflow for galaxies in the same stellar mass range as the observations
(or several orders of magnitude for less massive systems).

The observational papers are split as to whether outflows commonly escape \citep{Carniani2024,Saldana-Lopez2025}
or not \citep{Cooper2025,Xu2025}, though this may also depend largely on definition.
Nonetheless, it is commonly remarked that this has a bearing on whether galaxies can enrich the IGM with metals or not.
We find that our galaxies ubiquitously enrich the IGM to large radii (Kapahtia et al. in prep.).
This is not necessarily driven by the metals carried by the warm, ionized outflows traced by \Halpha and \OIII,
but by the very hot, fast components that the observations would not see.
These generally have a subdominant contribution to the total mass loading (though by no means insignificant, as we
will discuss below), but they make up for this by being highly metal enriched, often to many times solar metallicity,
as they consist of SN ejecta that has undergone comparatively little mixing
with the ISM when compared to the material that likely makes up the warm outflow.

\citet{Carniani2024} report mass loadings that are a factor of 3 lower than simulations,
specifically naming TNG, EAGLE and FIRE \citep{Nelson2019a,Mitchell2020,Muratov2015,Pandya2021},
at the same
stellar masses and redshifts.
Modulo the caveats expressed above, our mass loadings are more comparable to those
reported by \citet{Carniani2024} than they are to those simulations,
as we shall show in the next section.
\citet{Cooper2025} and \citet{Xu2025} report no obvious evolution
of the mass loading factor with redshift over the range probed;
we likewise see no trend, with the caveat that we have a small sample
which is not independent (i.e. the same galaxies appear at multiple redshifts).
Likewise, \citet{Carniani2024}, \citet{Cooper2025} and \citet{Xu2025}
report no evolution
in velocities with redshift. Again, this is hard for us to examine given
our small sample, but we also see no obvious trend, bearing in mind the
difference in our definition of outflow velocity.

All four papers report no (or little) trend between velocity and stellar mass.
Here we perhaps differ, but the issue is nuanced. Our finding that mass loading declines with stellar
mass while energy loading remains flat (\cref{fig:subs_v200_mstar_loads_0p2r200_multiz})
necessarily results in the specific energy of the outflow
increasing with stellar mass (\cref{fig:subs_v200_mstar_especific_0p2r200_multiz}).
The outflows are highly multiphase (\cref{fig:histograms_219612_L16_z5.5_tworadii,fig:histograms_219612_L16_z8.0_tworadii}),
so this does not necessarily mean that the winds are monolithically hotter and faster,
but that a greater portion of the total mass flow is placed into a high specific energy component.
As shown in \cref{fig:hotfrac_mstar_0p2r200_multiz},
the fraction of the total mass outflow rate through $0.2r_{200\mathrm{c}}$ (applying the $v_{200\mathrm{c}}$ cut)
made up of gas hotter than $10^{4.5}\,\mathrm{K}$ increases roughly as $M_\star^{0.3}$
with a normalisation of $\sim$40 per cent at $\sim10^8\,\Msun$.
This has the consequence that the fraction of the total mass outflow rate
contained in a component hotter than the observations can see likely
increases with mass.
However, while going in the right direction, the $M_\star^{0.3}$ dependence cannot alone reconcile the
slope of $\eta_M$ vs $M_\star$ as seen in some observations when compared to our (and other) simulations
\citep[e.g.][report a power law slope of -0.9 versus our $\sim-0.4$]{Carniani2024}.
Other contributors to the discrepancy may be nuances of emission weighting and selection effects.

Equivalently, the evolving phase structure of the outflows with stellar mass may explain why the observations of warm, ionised gas
do not see such a strong dependence of the outflow velocity on the stellar mass as we do.
Our \cref{fig:vfrac_cool_vs_all_0p2r200_multiz} hints at this effect, showing
that only considering gas of $10^{4.5}\,\mathrm{K}$ or cooler
when evaluating the velocity distribution systematically biases the maximum
velocity down for higher velocities, compared to considering all gas, when weighted by contribution
to the total mass outflow rate;
the systems that drive the fastest outflows (which are the most massive)
put a larger fraction of their outflow mass into hot gas.
Making the leap to observations is more complex, as their $v_\mathrm{out}$
is essentially emission--weighted rather than mass flux--weighted, however the same principle may apply.
We will explore this in future work.

While the effect we report in the previous paragraph is the evolution of 
the hot gas fraction in the outflow with mass,
we find that the fraction of cold (i.e. substantially below $10^4\,\mathrm{K}$)
contribution to the outflow
is anti-correlated with stellar mass (which also impacts the interpretation of the observations),
but this is only a noticeable effect prior to reionization (see \Cref{app:the_cold_gas_fraction_of_outflows}).
As we note elsewhere in the paper, however, our treatment of the photoionization and photoheating
of diffuse gas included on-the-fly in the simulation is not sufficiently accurate
to make strong remarks on this, prior to future postprocessing.

\subsection{Comparison to simulations} \label{sub:comparison_to_simulations}
\begin{figure*}
\centering
\includegraphics{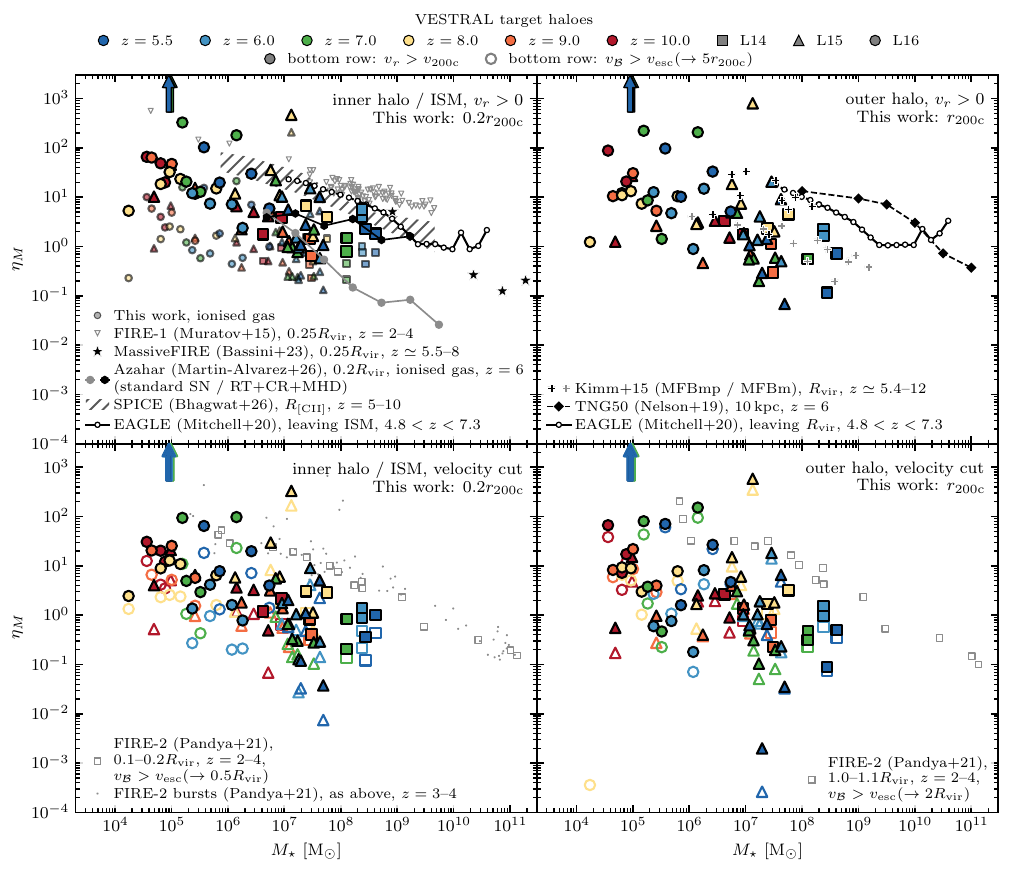}
\caption{A comparison of our 100~Myr time--averaged mass loading factors as a function of stellar mass for our target haloes versus other simulations in the literature
(details in the main text). There is a multitude of different methods of measuring outflows adopted, as well as measurements at various radii,
so comparison should be treated as qualitative.
We have split the comparison into four panels. The top row compares to data that includes gas at all velocities, whereas the bottom row
imposes a (Bernoulli) velocity cut of some form. The left panel gathers data that broadly probe outflows in the inner halo, whereas the right
panel examines larger scales.
We have endeavoured to include the relevant dataset(s) from our simulation in each panel for comparison.
The top left panel also includes our measurements for \ion{H}{ii} mass outflow rates for comparison with the Azahar data;
we caution that our treatment of photoionization in diffuse gas is inaccurate, so these should be regarded as a lower limit.
Our simulations show broadly the same scaling of mass loading with stellar mass as other simulations, but with a lower normalisation.
Note that our VESTRAL simulations have a gas mass resolution $\sim1-4$ orders of magnitude finer than the other simulations that we compare against.
} 
\label{fig:lit_sims_mstar_loads_multiz} 
\end{figure*}

In \cref{fig:lit_sims_mstar_loads_multiz}, we have compiled reported $M_\star - \eta_M$ data from simulations in the literature
that overlap (or are close to) our redshift range.
A variety of definitions, time--averaging and measurement radii are adopted in the literature, making a comparison challenging,
so this is necessarily only a general comparison.
We have grouped the datasets according to whether they broadly probe inner or outer halo scales and whether
they impose any cut on the (Bernoulli) velocity. We then compare to our most appropriate dataset.
As a reminder, our L16, L15 and L14 simulations have target gas cell mass resolutions of $3\,\Msun$, $24\,\Msun$ and $192\,\Msun$, respectively.
VESTRAL is by far the highest resolution simulations in this space, achieving baryonic mass resolutions of the order of $\sim10-10^4$ times
finer than the literature works.

The data from \citet{Nelson2019a} are taken from TNG50, the parent volume of VESTRAL. It has a gas mass resolution of $8.5\times10^4\,\Msun$,
which is 440 and $2.8\times10^4$ coarser than our L14 and L16 simulations, respectively.
The TNG model \citep{Pillepich2018} prescribes energy loadings and wind velocities (therefore indirectly, mass loadings)
from the ISM, which are calibrated to match a set of $z = 0$ properties.
\citet{Nelson2019a} does not report these ``input'' loadings, rather the emergent mass loadings 10~kpc away from the galaxy.
We plot the median trend as a function of stellar mass at $z = 6$; the lowest mass bin
(the lowest mass resolvable galaxies in TNG50) just overlaps our sample. However, note that VESTRAL's stellar
mass--halo mass relation has a much higher normalisation than TNG50, see Nelson et al. 2026.
For our two most massive haloes, h1958L14 and h5072L14,
$r_{200\mathrm{c}}$ at $z = 6$ is 9.5~kpc and 8.7~kpc, respectively, so comparable to the 10~kpc used by \citet{Nelson2019a}.
The VESTRAL haloes have mass loadings a factor of $\sim$0.8--1.3 dex lower than the TNG50 relation, where we overlap in stellar mass,
when taken at face value.

The data from \citet{Mitchell2020} are taken from the EAGLE simulation, a 100~cMpc volume.
This is the coarsest resolution simulation to which we compare, with an SPH particle mass of $1.81\times10^6\,\Msun$
(i.e. $9\times10^3$ times coarser than the cell mass of our L14 runs, without accounting for the smoothing of
resolution over the SPH kernel).
EAGLE does not prescribe wind properties at injection, but uses an effective model
for SN feedback \citep[stochastic heating, see][]{DallaVecchia2012} to combat its coarse resolution,
which is calibrated to match certain observables.
In contrast to the other datasets presented, \citet{Mitchell2020} measure outflows in a Lagrangian sense,
by tracking the transfer of SPH particles between different regions of the halo. We plot both their
galaxy scale (out of the ISM) and halo scale (across the virial radius) mass loadings.\footnote{\citet{Mitchell2020}
also apply an instantaneous radial velocity cut of 0.125 times the maximum circular velocity, $V_\mathrm{max}$, to their galaxy scale outflowing gas,
as well as a time averaged (over 1/4 dynamical times) radial velocity cut of $0.25 V_\mathrm{max}$ to both measurements.
These cuts are relatively low compared to our $v_{200\mathrm{c}}$ or escape velocity cuts (and they report being relatively insensitive to it),
so we plot the data in our $v_r > 0$ panels.}
We plot their $4.8 < z < 7.3$ bin.
Where we overlap in stellar mass ($\sim10^{8.3}$--$10^{8.6}$), the EAGLE measurement lies $\sim0.5$~dex above our median in the inner halo
and 1~dex at the outer halo.
Note that EAGLE (and TNG50) also includes AGN feedback, which becomes important
at the massive end.
Over most of cosmic time, \citet{Mitchell2020} find that their halo scale outflows are larger than
their galaxy scale (by more than an order of magnitude at $z = 0$),
indicating an entrainment of CGM gas.
However, above $z = 2.4$ (including the redshift range we plot), the ratio is at or slightly lower than unity.
This is qualitatively consistent with our result for many of our galaxies (see \cref{fig:subs_v200_mstar_loads_0p2vsr200_multiz}).

The \citet{Muratov2015} dataset is drawn from the FIRE-1 zoom-in suite, with
mass resolution ranging from $260\,\Msun$ to $5.9\times10^4\,\Msun$ for their lowest and most massive galaxies, respectively.
These are measured at $0.25r_\mathrm{vir}$ without a velocity cut, between $z = 2 - 4$.
Their $\eta_M$ lie above the vast majority of our data.
Extrapolating their reported redshift trend, this discrepancy is likely to increase for our redshift range.
At the same redshift range $z = 2-4$, with mass resolution $250\,\Msun$ to $3.3\times10^4\,\Msun$,
\citet{Pandya2021} measure outflows at $0.1-0.2r_\mathrm{vir}$ and $1.0 - 1.1r_\mathrm{vir}$
from the FIRE-2 suite.
They impose a Bernoulli velocity cut to isolate gas potentially capable of escaping to $0.5r_\mathrm{vir}$ or $2r_\mathrm{vir}$, respectively.
Their data lies a considerable distance above ours, whether we impose the $v_{200\mathrm{c}}$ or (our more aggressive) $v_\mathcal{B}$ cut.
MassiveFIRE \citep{Bassini2023} uses the FIRE-2 model \citep{Hopkins2018a} to simulate massive galaxies at high redshift,
with a mass resolution of $3.6\times10^4\,\Msun$. We do not overlap in mass range, though their lowest mass point is close;
its mass loading is a factor of a few higher than an extrapolation of our data would imply.
In general, VESTRAL galaxies exhibit a broadly similar power law slope for $M_\star$ versus $\eta_M$ as predicted
by FIRE-1 and FIRE-2, but have a lower normalisation ($\sim1$ dex) and larger scatter.

\citet{Kimm2015} carried out a series of zoom-in simulations of a Milky Way--like galaxy to $z = 3$, to explore a variety
of SN feedback prescriptions. They are AMR simulations, with a variety of refinement criteria, to a minimum cell size of 12~pc.
Comparing the resolution between (quasi-)Lagrangian and Eulerian schemes is not straightforward, but for reference,
their final level of refinement is triggered (if not already) at a density of $340\,\mathrm{cm^{-3}}$,
which is a cell mass of $1.9\times10^4\,\Msun$ (the same mass also at their star formation density of $42.5\,\mathrm{cm^{-3}}$ with a 24~pc cell).
Star particles have a minimum mass of $610\,\Msun$, but can be higher.
We plot points from their MFBm simulation between $z \approx 5.4 - 12$,\footnote{We infer the redshift range from their fig. 5,\
which shows stellar mass as a function of time.} 
which uses a mechanical SN feedback scheme that is conceptually
similar to what the \textsc{Imladris} model deployed in VESTRAL falls back to when the Sedov-Taylor phase is not resolved,
as well as their more efficient MFBmp model, which attempts to account for unresolved ISM porosity.
We see that the mass loading factor for their MFBm model broadly agrees with our
outflows at $r_{200\mathrm{c}}$, both in normalisation and slope.
Their MFBmp model produces higher mass loading factors, overlapping with the upper range of our measurements.
The latter model regulates the stellar mass of the galaxy much more efficiently than the MFBm model.

\citet{Bhagwat2026} report mass loadings as a function of stellar mass for galaxies in the SPICE \citep{Bhagwat2024}
set of cosmological volume simulations, run to $z = 5$.
There are three fiducial 10 cMpc/h volumes, with three variations of SN feedback, which are
implemented along similar lines to the \citet{Kimm2015} scheme (for more details, see the paper).
SPICE also uses on-the-fly moment-based radiative transfer, with the M1 closure.
SPICE reaches a finest AMR resolution of $\sim32$~pc at $z = 5$.
Star particles have a minimum mass of $970\,\Msun$, but can be higher.
The mass loadings are reported as a flux through an observationally motivated
$R_{\mathrm{[CII]}}$ radius, which is related to the extent of [CII] emission.
We refer the reader to the paper for details, but note that this ranges from $\sim0.5-3$~kpc
over the mass range shown.
We plot a shaded region which encompasses the median relations, over the range $z = 5-10$, for the
three SN feedback variation volumes.
With the caveat that the distance from the galaxy is not completely consistent between the two datasets,
we see that our highest mass--loading points at our lowest redshifts just overlap with the SPICE loading
factors (but note that our stellar mass--halo mass relation is somewhat above that of SPICE, see Nelson et al. 2026),
but most points lie below.

Finally, we show results from the Azahar suite of large volume zoom-in simulations \citep{Martin-Alvarez2026}, also using an AMR code (RAMSES, as in \citealt{Kimm2015} and SPICE).
The suite is run to $z = 3$, though we show the $z = 6$ results which overlap with our data.
Azahar reaches a finest spatial resolution of 24~pc.
The suite employs a SN feedback scheme similar to \citet{Kimm2015}; this is used in the standard SN simulation which we show.
Additionally, the flagship simulation also include magnetohydrodynamics, M1 based radiative transfer and cosmic rays
(the non-thermal simulation).
\citet{Martin-Alvarez2026} only report the mass loadings for ionised hydrogen, in order to compare to observations.
We therefore also plot our ionised hydrogen mass loadings.
This is of course not an entirely fair comparison, since the Azahar non-thermal simulation has the ability to ionize
gas in outflows with its local sources, whereas the VESTRAL simulations
(and indeed the Azahar standard SN simulation) must rely on the UV background alone,
so must be considered lower limits until we post-process our simulations.
For this reason, we caution against comparing these mass loading factors to the observations.
Regardless, taking the comparison at face value, our ionized gas loadings lie 
$\sim0.5$~dex below both Azahar simulations at $M_\star \lesssim 10^{7.5},\Msun$, 
approach the standard SN run at $\sim10^{7.7},\Msun$, and lie between the two runs 
at $M_\star \gtrsim 10^{8},\Msun$.
Since our ionized fractions of warm/cool gas largely rely on the UV background alone,
the offset at low mass may narrow once we account for photoionization from local sources.
The Azahar run with cosmic rays and RT drives more ionized material in outflows in Azahar than SN feedback alone, though it is hard to disentangle the impact of the photoionizing radiation vs
stronger wind launching due to cosmic rays.
We note that SNe will be almost entirely unresolved in Azahar;
in VESTRAL, the ST phase is resolved for the majority of SNe at L16 and L15,
so it would be interesting to see the relative impact of cosmic rays on our simulations.
\citet{Martin-Alvarez2026} also report that the addition of the non-thermal physics
leads to burstier star formation. However, with a typical star particle mass of
$4\times10^4\,\Msun$ (corresponding to $\sim400$ CCSN progenitors),
Azahar is vulnerable to overestimating such burstiness (as well as outflow mass loadings),
compared to our star-by-star method, by artificially correlating SNe \citep[see][]{Smith2026}.

Finally, we briefly discuss the findings of \citet{McClymont2025}, who analysed
star formation burstiness and outflows with the THESAN-zoom \citep{Kannan2025} zoom-in suite.
THESAN-zoom performed \textsc{Arepo} simulations to $z = 3$, targeting haloes
with a mass of $\sim10^8 - 10^{13}\,\Msun$ at that redshift, with
baryonic mass resolution ranging from $142 - 9090\,\Msun$.
Nelson et al. 2026, fig. 2, shows a comparison of the demographics
and resolution of THESAN-zoom versus VESTRAL; though there is a region of overlap,
we target lower mass galaxies at finer resolution (and stop at $z = 5.5$).
THESAN-zoom combines elements of the SMUGGLE \citep{Marinacci2019}
star formation and feedback model with M1-based radiative transfer,
alongside an ad hoc ``early feedback'' momentum injection, calibrated to
target stellar mass--halo mass predictions from abundance matching.\footnote{We have performed
no calibration procedure for the \textsc{Imladris} model as deployed in VESTRAL.}
\citet{McClymont2025} do not report mass loadings vs stellar mass, so THESAN-zoom does not appear
in \cref{fig:lit_sims_mstar_loads_multiz}.
However, they report qualitatively the same features in the outflow driving cycle that we see in VESTRAL
i.e. a sequence of enhanced inflow, star formation and outflow.
By cross-correlating these signals, they infer a median temporal offset of 41~Myr and 21~Myr between
the inflow -- SFR -- outflow episodes on inner halo scales, with a longer lag (and weaker correlation)
further out into the CGM.
We have not yet performed this quantitative analysis on our own simulations
(though it is perhaps a fruitful avenue for future work),
but as described in \cref{subsec:time_evolution}, we see a similar picture, albeit
frequently with more catastrophic blow-out events in our lower mass galaxies, which
are below the THESAN-zoom sample.
\citet{McClymont2025} also distinguish between bursts driven by external (e.g. mergers or clumpy, cold accretion)
versus internal processes (e.g. recycling material, CGM cooling etc.).
We see signatures of both, but anecdotally the former is more common;
however, we stop our simulations at $z = 5.5$, while \citet{McClymont2025}
report the latter is more prevalent at late times (to $z = 3$).
An examination of these phenomena in more detail in the VESTRAL suite
would be an interesting point of comparison.
Rohr et al. in prep. will explore the various mechanisms
at play in merger-induced starbursts, both in the central and satellite galaxy.

\section{Conclusion} \label{sec:conclusion}
VESTRAL is a new suite of high resolution cosmological zoom-in simulations of
the first billion years of cosmic history.
The suite spans a stellar mass range of $\sim10^5 - 10^9\,\Msun$ at $z = 5.5$,
achieving a mass resolution of $3\,\Msun$ in the highest resolution simulations.
It makes use of the \textsc{Imladris} model \citep{Smith2026}
to model star formation and stellar feedback with individual stars,
and a multiphase ISM.
Further details of our adopted model can be found in Nelson et al. 2026,
which introduces the VESTRAL suite.

The high gas resolution, coupled with the star-by-star approach (linking stellar feedback to the evolution of individual stars),
provides a high degree of physical fidelity for capturing supernova feedback--driven galactic winds
in the full cosmological context.
This is particularly timely, as JWST has recently unlocked observations of such
outflows from low and medium mass galaxies during the early universe for the first time.
In this work, we presented an initial overview of properties of galactic outflows in
the VESTRAL suite, as well as their regulation of the baryon content of haloes.
Our main findings are as follows:
\begin{enumerate}
\item VESTRAL galaxies show a wide variety of outflow phenomena, ranging from blow-out events that temporarily quench the galaxy by sweeping
up the entire ISM (\cref{fig:image_219612_L16}),
to episodic outflows venting from the ISM without causing disruption (\cref{fig:image_23908_L15}), to consistent strong outflows that propagate around efficient filamentary accretion (\cref{fig:image_1958_L14}).

\item Most galaxies experience sequences of enhanced inflow in the inner halo, followed by enhanced star formation, leading to an increase in outflow launching (\cref{fig:subs_flows_1,fig:subs_flows_2}).
These events are often triggered by mergers. This sequence frequently causes bursty star formation histories, particularly in lower mass galaxies.
Instantaneous mass and energy loading factors vary significantly on short timescales, as the sequence progresses (\cref{fig:subs_v200_mstar_loads_0p2r200}).
Taken at face value, our instantaneous mass loadings are broadly consistent with observations, though we have not yet forward-modelled the simulations into the observational domain.

\item Averaging over 100~Myr timescales, galaxies over most of our mass range display mass loading factors greater than unity (\cref{fig:subs_v200_mstar_loads_0p2r200_multiz}), though this drops when only including gas likely
to escape to large distances from the halo (\cref{fig:subs_v200_mstar_loads_vesc_0p2r200_multiz}). The net mass flow across $r_{200\mathrm{c}}$ points inwards for most haloes for most of their evolution (\cref{fig:subs_netout_r200_multiz.pdf}). We see little redshift evolution in the baryon fraction of the haloes at fixed halo mass,
until heating of the CGM/IGM by the UV background begins to reduce inflow efficiency for the lower mass haloes in our sample (\cref{fig:subs_m200_fbar_multiz_inst}).

\item Our mass loading factors decline with increasing stellar mass, but energy loadings remain flat. This results in the average specific energy of the outflows increasing with
mass (\cref{fig:subs_v200_mstar_especific_0p2r200_multiz}).

\item Our outflows are highly multiphase, typically carrying a large proportion of the total mass flux in a $\sim10^4\,\mathrm{K}$ phase that reaches a few hundreds of $\kms$,
while the energy flux is dominated by a hot ($\sim10^5 - 10^8\mathrm{K}$), fast (reaching $\sim1000\,\kms$) phase, which is highly metal enriched (\cref{fig:histograms_219612_L16_z5.5_tworadii,fig:histograms_219612_L16_z8.0_tworadii,fig:cumulative_flux_0p2r200_z5.5,fig:cumulative_flux_0p2r200_z8.0}).

\item The increase in average specific energy as a function of stellar mass manifests as an evolving mass outflow fraction carried in the hot phase (\cref{fig:hotfrac_mstar_0p2r200_multiz}).
The mass outflow rate through $0.2r_{200\mathrm{c}}$ carried in material hotter than $10^{4.5}\,\mathrm{K}$ increases roughly as $M_\star^{0.3}$, with a normalisation of around 40 per cent at $10^8\,\Msun$.
Such a phase would not be accounted for in rest--frame optical emission line observations of galactic winds (e.g. \Halpha, \OIII),
with potential consequences for the interpretation of the scalings of mass outflow rates and outflow velocities with galaxy properties in observational surveys.

\end{enumerate}

In this first overview of galactic outflows in VESTRAL, we presented robust and well defined measurements of outflow properties in the simulations (e.g. mass outflow rates through shells)
which we compared qualitatively to observations at face--value.
To properly make the comparison and fully take advantage of the wealth of state-of-the-art high redshift outflow observations,
we intend to fully forward-model the simulations in future works, extracting measurements of our outflows from simulated emission line profiles.

\vspace{-4ex}
\section*{Acknowledgements}
DN acknowledges funding from the Deutsche Forschungsgemeinschaft
(DFG) through an Emmy Noether Research Group
(grant number NE 2441/1-1). This work is co-funded by the European
Union (ERC, COSMIC-KEY, 101087822, PI: Pillepich).
This work is supported by the Deutsche Forschungsgemeinschaft
(DFG, German Research Foundation) under Germany's
Excellence Strategy EXC 2181/1 - 390900948 (the Heidelberg
STRUCTURES Excellence Cluster).
RSK acknowledges financial support from the ERC via Synergy Grant ``ECOGAL'' (project ID 855130) and via the MSCA DN ``StarTrails'' (project ID 101310338).
In addition RSK is grateful for funding from DFG and ANR for project ``STARCLUSTERS'' (funding ID KL 1358/22-1). 
The simulations have been
partly run on computing time awarded under the CosmoGASSISM
project on the HoreKa and HoreKa2 supercomputers,
jointly supported by the Federal Ministry of Research, Technology
and Space and the state governments participating in
the National High-Performance Computing (NHR) joint funding
program (Project ID p0024779, co-PIs: Nelson/Smith).
Additional simulations and analysis have used the Vera cluster
of the Max Planck Institute for Astronomy (MPIA)
and the Orion cluster of the Max Planck Institute for Astrophysics (MPA),
as well as
the Raven and Viper clusters, all operated by the Max Planck
Computational Data Facility (MPCDF).
The authors
acknowledge support by the High Performance and Cloud
Computing Group at the Zentrum f{\"u}r Datenverarbeitung of the
University of T{\"u}bingen, the state of Baden-W{\"u}rttemberg through
bwHPC and the German Research Foundation (DFG) for funding
under Project number 455787709 (bwForCluster BinAC 2).
We also acknowledge computing resources provided through bwHPC under grant INST 35/1597-1 FUGG, and access to the data storage infrastructure SDS@hd funded through grants INST 35/1803-1 FUGG and INST 35/1804-1 LAGG.
The following open source software packages were used in this work:
\texttt{Astropy} \citep{AstropyCollaboration2013,AstropyCollaboration2018,AstropyCollaboration2022},
\texttt{Grackle} \citep{Smith2017},
\texttt{Matplotlib} \citep{Hunter2007},
\texttt{NumPy} \citep{Harris2020},
\texttt{Scientific colour maps} \citep{Crameri2023}
and \texttt{vortrace} (Beane \& Smith in prep.).

\section*{Data Availability}

The data underlying this article will be shared on reasonable request to the corresponding author.
The simulations themselves will be publicly
released in the future, with data and access structures similar
to the IllustrisTNG release \citep{Nelson2019b}.



\bibliographystyle{mnras}
\bibliography{references}


\appendix
\section{The cold gas fraction of outflows} \label{app:the_cold_gas_fraction_of_outflows}
\begin{figure}
\centering
\includegraphics{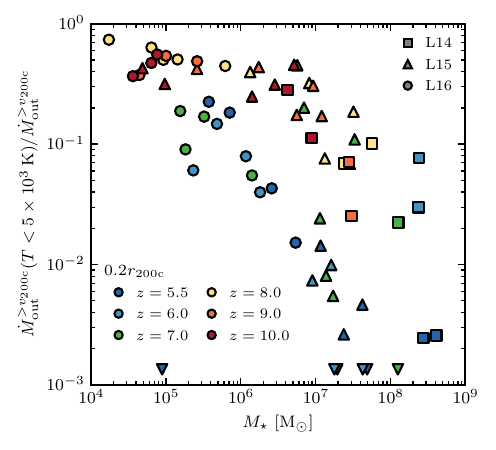}
\caption{The fraction of the total mass outflow rate (for gas moving faster than $v_{200\mathrm{c}}$) though $0.2r_{200\mathrm{c}}$
in gas colder than 5000~K. Downward arrows mark systems with cold fractions below $10^{-3}$.
There is only substantial contributions of cold gas prior to the onset of reionisation $z \geq 8$;
however these must be considered upper limits due to our treatment of photoionizing/photoheating radiation from stellar sources (see text).
} 
\label{fig:coldfrac_mstar_0p2r200_multiz} 
\end{figure}

\Cref{fig:coldfrac_mstar_0p2r200_multiz} shows the contribution of cold ($T < 5000~\mathrm{K}$) to the total mass outflow rates
through $0.2r_{200\mathrm{c}}$ in an analogous manner to \cref{fig:hotfrac_mstar_0p2r200_multiz}.
The results are largely insensitive to changes of this temperature threshold between 3000 -- 8000~K.
Prior to the onset of the UV background ($z \geq 8$), cold gas makes up a significant proportion of the outflow,
declining with stellar mass above $M_\star \sim 10^6\,\Msun$ (where it contributes around half the outflow rate) approximately as $M_\star^{-0.3}$.
Once the UV background is established, the contribution of cold gas drops by one to two orders of magnitude.
Photoheating from ionizing radiation is therefore likely to be a very important factor in the balance of cold gas.
However, recall that out treatment of ionizing radiation from local sources (i.e. stars within the galaxy)
is limited, only accounting for the \HII regions within 50~pc of a star.
Thus, the pre-reionization values must be treated as upper limits.
Likewise, our treatment of the UV background is an approximation, assuming a spatially uniform (but time varying)
history with a self-shielding prescription that depends only on local density, not absorbing column.
The cold gas content of the outflows is therefore likely to be sensitive to these details,
so we refrain from making any strong inferences on this from our simulations, pending more accurate post processing.

\section{Impact of $v_{200\mathrm{c}}$ velocity cut} \label{app:impact_of_v_200}
\begin{figure}
\centering
\includegraphics{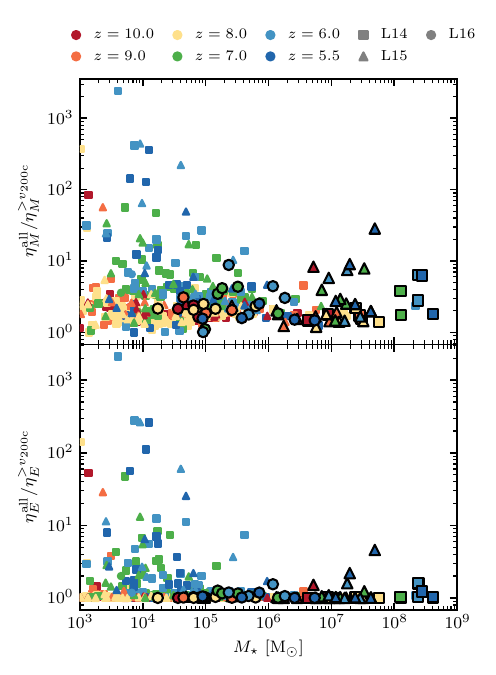}
\caption{The ratio of mass (top) and energy (bottom) loadings when including all gas versus excluding gas with velocities below $v_{200\mathrm{c}}$,
through $0.2~r_{200\mathrm{c}}$, as a function of stellar mass. We time--average over the 100~Myr preceding each redshift.
Including all gas enhances mass loading factors by a factor of a few for most target galaxies, while the contribution to the energy loading
is typically minimal. We therefore conclude that such low velocity components are best not considered part of the true outflow. Note that some of the non-target haloes experience larger enhancements; we discuss this in the main text.
} 
\label{fig:subs_allvsv200_mstar_loads_multiz} 
\end{figure}

\begin{figure*}
\centering
\includegraphics{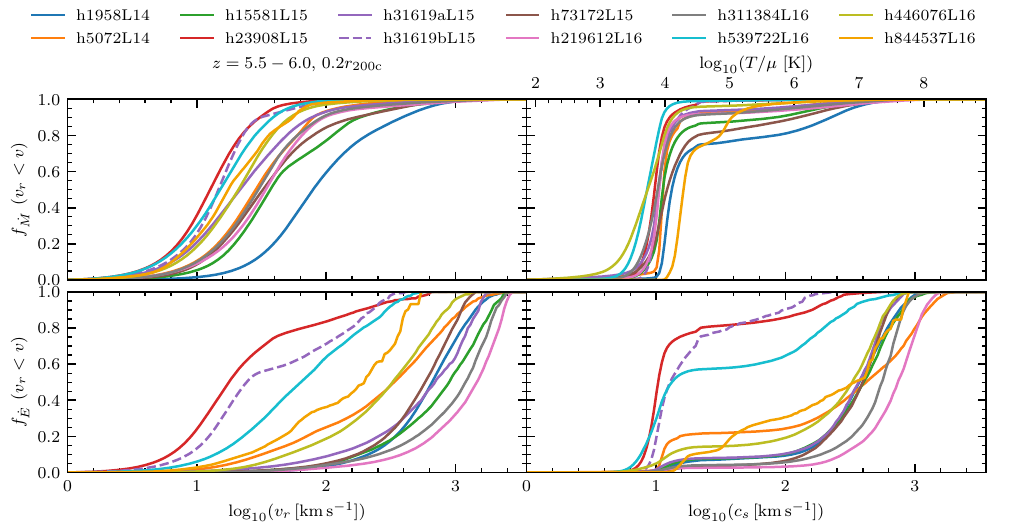}
\caption{We reproduce \cref{fig:cumulative_flux_0p2r200_z5.5}, but omit the cut on gas velocities below $v_{200\mathrm{c}}$.
This has the obvious consequence of increasing the mass apparently carried by low velocity and temperature material, but as we argue in the text,
this does not form part of the true outflow.
} 
\label{fig:cumulative_flux_0p2r200_z5.5_nocut} 
\end{figure*}

\begin{figure}
\centering
\includegraphics{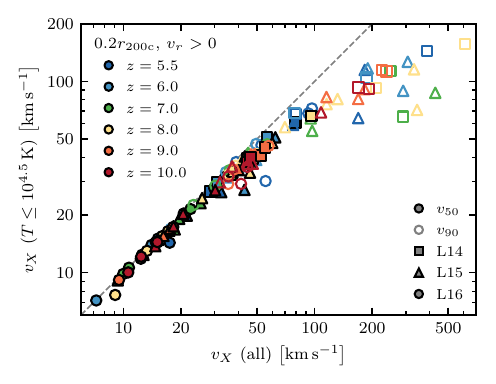}
\caption{We reproduce \cref{fig:vfrac_cool_vs_all_0p2r200_multiz}, but omit the cut on gas velocities below $v_{200\mathrm{c}}$.
The trend remains the same, just with a normalisation to lower velocities.
} 
\label{fig:vfrac_cool_vs_all_0p2r200_multiz_nocut} 
\end{figure}

We frequently exclude material moving slower than $v_{200\mathrm{c}}$ in our analyses, in order to consider only dynamically relevant gas motions when
compared to the halo velocity scale, while not requiring that such material need escape to large distances.
In particular, we wish to avoid interpreting material ``sloshing'' around in the halo as outflows, particularly for the smaller, disturbed
systems where portions of the ISM may extend through $0.2r_{200\mathrm{c}}$ or during mergers.
In \cref{fig:subs_allvsv200_mstar_loads_multiz}, we compare the ratio of 
mass and energy loadings calculated from all outflowing material at $0.2r_{200\mathrm{c}}$ when compared to the $v_{200\mathrm{c}}$ exclusion.
For the target haloes, considering all material leads to an enhancement of a factor of a few in the mass loading.
There is no obvious trend either with mass or redshift.
For the vast majority of the target haloes, there is no appreciable enhancement in the energy loading when including this material.
Taken together, this indicates that the $v_{200\mathrm{c}}$ cut is a useful and relatively unbiased shorthand for the outflowing material we are interested in.
The enhancements can be much larger for the low mass, uncontaminated, non-target haloes of the more massive zoom-in simulations.
This is because these systems are typically small and undergoing significant interactions as they fall towards the target halo,
which leads to large gas motions at low velocity, as well as issues with establishing a robust bulk velocity for such systems.

\Cref{fig:cumulative_flux_0p2r200_z5.5_nocut,fig:vfrac_cool_vs_all_0p2r200_multiz_nocut}
contain equivalents of \cref{fig:cumulative_flux_0p2r200_z5.5,fig:vfrac_cool_vs_all_0p2r200_multiz}, respectively,
with the $v_{200\mathrm{c}}$ cut removed.
These indicate that the interpretation of the latter figures in the main text is not substantially
altered when including this additional low velocity material.

\section{Impact of resolution} \label{app:impact_of_resolution}

\begin{figure*}
\centering
\includegraphics{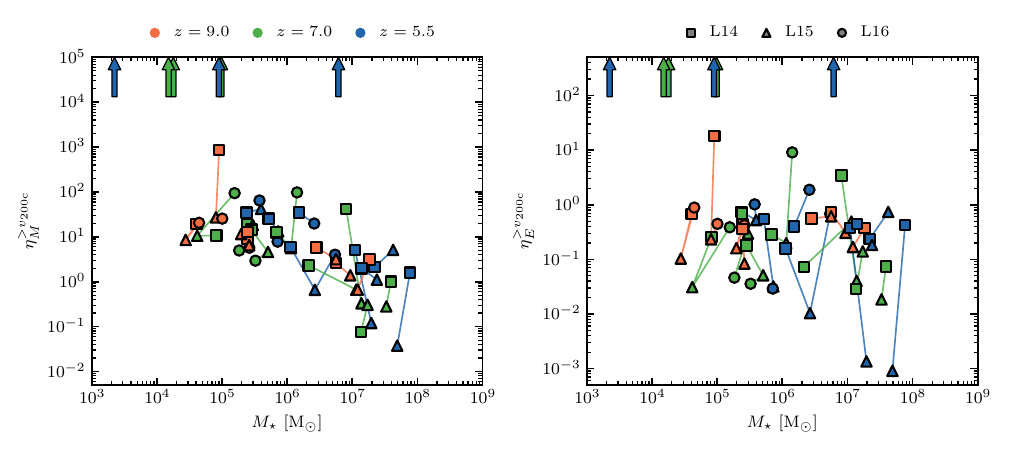}
\caption{Mass and energy loading factors through $0.2r_{200\mathrm{c}}$ at three redshifts for target haloes,
demonstrating the impact of resolution. We include simulations from the main body of the paper where we have completed runs to $z=5.5$ at more than one resolution.
Each set of simulations (L16-L15-L14 or L15-L14) are linked with lines.
Both stellar mass and loading factors vary significantly between the different simulations of a set.
However, there is no significant trend, the variations being consistent with chaotic variations
inherent to galaxy formation.
} 
\label{fig:res_mstar_loads_0p2r200_z5.5_7_9} 
\end{figure*}

In \cref{fig:res_mstar_loads_0p2r200_z5.5_7_9} we explore the dependence of our results on
resolution, specifically in the stellar mass--loading relations.
We plot simulations presented in the main text alongside their lower resolution versions, where available (i.e. fiducial simulations at L16 also have L15 and L14 versions, fiducial simulations at L15 also have L14 versions).
It can be seen that there are often significant variations in
stellar mass or loading factors between different resolution
variants of the same initial conditions.
However, there is no significant trend.
We note that at the resolution employed by the VESTRAL suite,
we should expect reasonably stable resolution
convergence in the \textsc{Imladris} model as far as outflows are concerned,
as shown in \citet{Smith2026}.
That work showed that star formation can become burstier
and wind driving stronger in idealised, low redshift setups
once there are significantly more than one SN progenitor per star particle,
on average, due to the resulting modulation of SN clustering.
This is not the case for L16 and L15 as they are true star-by-star simulations.
L14, using discretised population mode, produces on average 1.7 SNe
per star particle; this does not cause a significant enough artificial
boost to SN clustering to impact resolution convergence.
In fact, any resolution trend would appear to be sub-dominant
to stochastic variations,
as expected from the chaotic nature of galaxy formation
\citep[e.g.][]{Genel2019,Keller2019}; this is explored in more detail in the
appendix of Nelson et al. 2026.


\bsp	
\label{lastpage}
\end{document}